\documentclass[aps,10pt,notitlepage,prd,superscriptaddress,nofootinbib]{revtex4-2}
\usepackage{amsmath}
\usepackage{xcolor}
\usepackage[mathscr]{eucal}
\usepackage{amssymb}
\usepackage{amsthm}
\usepackage{bbold}
\usepackage{bm}
\usepackage{hyperref}
\usepackage{color}
\usepackage{latexsym}
\theoremstyle{plain}
\newtheorem{proposition}{Proposition}[section]
\theoremstyle{remark}
\newtheorem{remark}{Remark}[section]
\begin{document}
\newcommand{\bg}{\mbox{\boldmath $\gamma$}}
\newcommand{\F}{\textsf{F}}
\newcommand{\mult}[3]{({\bf{#1}},\,{\bf{#2}},\,{\bf{#3}})}
\newcommand{\disty}{\displaystyle}
\newcommand{\projection}[1]{{\strut #1\,\vrule\,}_{\,\theta=\bar\theta=0}}
\newcommand{\hQ}{{\hat Q}}
\newcommand{\hH}{{\hat H}}
\newcommand{\bhQ}{{\hat{ \overline Q}}}
\newcommand{\cbZ}{\overline{\cal Z}}
\newcommand{\cF}{{\cal F}}
\newcommand{\cK}{{\cal K}}
\newcommand{\cV}{{\cal V}}
\newcommand{\cQ}{{\cal Q}}
\newcommand{\cQh}{\widehat{\cal Q}}
\newcommand{\cbF}{\overline{\cal F}}
\newcommand{\bF}{{\overline F}}
\newcommand{\bQ}{{\overline Q}}
\newcommand{\tQ}{{\widetilde Q}}
\newcommand{\tbQ}{\widetilde{\overline Q}}
\newcommand{\tH}{{\widetilde H}}
\newcommand{\bxi}{{\bar x}}\newcommand{\bchi}{{\bar\chi}}
\newcommand{\bpsi}{{\bar\psi}}
\newcommand{\I}{{\rm i}}
\newcommand{\ba}{\begin{array}}
\newcommand{\ea}{\end{array}}
\newcommand{\bi}{\begin{itemize}}
\newcommand{\ei}{\end{itemize}}
\newcommand{\sfrac}[2]{\mbox{$\frac{#1}{#2}$}}
\newcommand{\D}{{\rm d}}
\newcommand {\bD}{\overline{D}}
\newcommand{\bmth}[1]{\mbox{\boldmath$#1$}}
\def\theequation{\arabic{equation}}
\newcommand{\vx}{{\vec r}}
\newcommand{\va}{{\vec a}}
\newcommand{\vp}{{\vec p}}
\newcommand{\vq}{{\vec q}}
\newcommand{\vd}{{\vec \partial}}
\newcommand{\bsigma}{\boldsymbol{\sigma}}
\newcommand{\bnabla}{\boldsymbol{\nabla}}
\newcommand{\bOmega}{\boldsymbol{\Omega}}
\newcommand{\A}{\mathbb{A}}
\newcommand{\R}{\mathbb{R}}
\newcommand{\C}{\mathbb{C}}
\newcommand{\Z}{\mathbb{Z}}
\newcommand{\N}{\mathbb{N}}
\newcommand{\Q}{\mathbb{Q}}
\newcommand{\OO}{\mathbb{O}}
\newcommand{\fa}{\mathfrak{a}}
\newcommand{\fb}{\mathfrak{b}}
\newcommand{\fc}{\mathfrak{c}}
\newcommand{\fd}{\mathfrak{d}}
\newcommand{\fe}{\mathfrak{e}}
\newcommand{\ff}{\mathfrak{f}}
\newcommand{\fg}{\mathfrak{g}}
\newcommand{\fh}{\mathfrak{h}}
\newcommand{\ffi}{\mathfrak{i}}
\newcommand{\fj}{\mathfrak{j}}
\newcommand{\fk}{\mathfrak{k}}
\newcommand{\fo}{\mathfrak{o}}
\newcommand{\fp}{\mathfrak{p}}
\newcommand{\fq}{\mathfrak{q}}
\newcommand{\ffl}{\mathfrak{l}}
\newcommand{\fu}{\mathfrak{u}}
\newcommand{\fv}{\mathfrak{v}}
\newcommand{\fm}{\mathfrak{m}}
\newcommand{\fn}{{\mathfrak{n}}}
\newcommand{\ft}{\mathfrak{t}}
\newcommand{\fr}{\mathfrak{r}}
\newcommand{\fs}{\mathfrak{s}}
\newcommand{\fw}{\mathfrak{w}}
\newcommand{\fx}{\mathfrak{x}}
\newcommand{\fy}{\mathfrak{y}}
\newcommand{\fz}{\mathfrak{z}}
\newcommand{\fA}{\mathfrak{A}}
\newcommand{\fB}{\mathfrak{B}}
\newcommand{\fC}{\mathfrak{C}}
\newcommand{\fD}{\mathfrak{D}}
\newcommand{\fF}{\mathfrak{F}}
\newcommand{\fG}{\mathfrak{G}}
\newcommand{\fH}{\mathfrak{H}}
\newcommand{\fI}{\mathfrak{I}}
\newcommand{\fJ}{\mathfrak{J}}
\newcommand{\fK}{\mathfrak{K}}
\newcommand{\fL}{\mathfrak{L}}
\newcommand{\fO}{\mathfrak{O}}
\newcommand{\fP}{\mathfrak{P}}
\newcommand{\fR}{\mathfrak{R}}
\newcommand{\fS}{\mathfrak{S}}
\newcommand{\fT}{\mathfrak{T}}
\newcommand{\fU}{\mathfrak{U}}
\newcommand{\fV}{\mathfrak{V}}
\newcommand{\fW}{\mathfrak{W}}
\newcommand{\fX}{\mathfrak{X}}
\newcommand{\fY}{\mathfrak{Y}}
\newcommand{\fZ}{\mathfrak{Z}}
\def\RR{\mathbb{R}}
\def\NN{\mathbb{N}}
\def\CC{\mathbb{C}}
\def\QQ{\mathbb{Q}}
\def\KK{\mathbb{K}}
\def\ZZ{\mathbb{Z}}
\def\SS{\mathbb{S}}
\def\PP{\mathbb{P}}
\newcommand{\bba}{\mathbf{a}}
\newcommand{\bb}{\mathbf{b}}
\newcommand{\bc}{\mathbf{c}}
\newcommand{\bd}{\mathbf{d}}
\newcommand{\bbe}{\mathbf{e}}
\newcommand{\bbf}{\mathbf{a}}
\newcommand{\bh}{\mathbf{h}}
\newcommand{\bk}{\mathbf{k}}
\newcommand{\bl}{\mathbf{l}}
\newcommand{\bn}{{\mathbf{n}}}
\newcommand{\bp}{{\mathbf{p}}}
\newcommand{\bbr}{\mathbf{r}}
\newcommand{\bu}{\mathbf{u}}
\newcommand{\bv}{\mathbf{v}}
\newcommand{\bw}{\mathbf{w}}
\newcommand{\bz}{\mathbf{z}}
\newcommand{\bzero}{\mathbf{0}}
\newcommand{\bA}{\mathbf{A}}
\newcommand{\bcA}{\boldsymbol{\cA}}
\newcommand{\bB}{\mathbf{B}}
\newcommand{\bC}{\mathbf{C}}
\newcommand{\bE}{\mathbf{E}}
\newcommand{\bH}{\mathbf{H}}
\newcommand{\bI}{\mathbf{I}}
\newcommand{\bJ}{\mathbf{J}}
\newcommand{\bL}{\mathbf{L}}
\newcommand{\bcL}{\boldsymbol{\cL}}
\newcommand{\bM}{\mathbf{M}}
\newcommand{\bN}{\mathbf{N}}
\newcommand{\bP}{\mathbf{P}}
\newcommand{\bR}{\mathbf{R}}
\newcommand{\bS}{\mathbf{S}}
\newcommand{\bT}{\mathbf{T}}
\newcommand{\bU}{\mathbf{U}}
\newcommand{\bV}{\mathbf{V}}
\newcommand{\bX}{\mathbf{X}}
\newcommand{\cA}{{\mathcal{A}}}
\newcommand{\cB}{\mathcal{B}}
\newcommand{\cC}{\mathcal{C}}
\newcommand{\cD}{\mathcal{D}}
\newcommand{\cH}{\mathcal{H}}
\newcommand{\cE}{\mathcal{E}}
\newcommand{\cG}{\mathcal{G}}
\newcommand{\cI}{\mathcal{I}}
\newcommand{\cJ}{\mathcal{J}}
\newcommand{\cL}{\mathcal{L}}
\newcommand{\cM}{\mathcal{M}}
\newcommand{\cN}{\mathcal{N}}
\newcommand{\cO}{\mathcal{O}}
\newcommand{\cP}{\mathcal{P}}
\newcommand{\cR}{\mathcal{R}}
\newcommand{\cS}{\mathcal{S}}
\newcommand{\cT}{\mathcal{T}}
\newcommand{\cU}{\mathcal{U}}
\newcommand{\cW}{\mathcal{W}}
\newcommand{\cX}{\mathcal{X}}
\newcommand{\cY}{\mathcal{Y}}
\newcommand{\cZ}{\mathcal{Z}}
\newcommand{\be}{\begin{equation}}
\newcommand{\ee}{\end{equation}}
\newcommand{\bea}{\begin{eqnarray}}
\newcommand{\eea}{\end{eqnarray}}
\newcommand{\nn}{\nonumber}
\newcommand{\kt}{\rangle}
\newcommand{\br}{\langle}
\newcommand{\cun}{\mbox{\scriptsize${\cal N}$}}
\newcommand{\cum}{\mbox{\scriptsize${\cal M}$}}
\newcommand{\pbr}{\prec}
\newcommand{\pkt}{\succ}
\newcommand{\ppbr}{\prec\!\!\!\prec}
\newcommand{\ppkt}{\succ\!\!\!\succ}
\newcommand{\cbr}{(\!(}
\newcommand{\ckt}{)\!)}
\newcommand{\pleq}{\preccurlyeq}
\newcommand{\pgeq}{\succcurlyeq}
\newcommand{\rg}{{\mbox{\small${\rm G}$}}}
\newcommand{\rk}{{\fK}}
\newcommand{\rx}{{\mbox{\scriptsize${\rm X}$}}}
\newcommand{\ry}{{\mbox{\small ${\rm Y}$}}}
\newcommand{\rz}{{\mbox{\scriptsize${\rm Z}$}}}
\newcommand{\rpsi}{{\mbox{\small $\Psi$}}}
\newcommand{\rv}{{\mbox{\small ${\rm V}$}}}
\newcommand{\rp}{{\rm p}}
\newcommand{\rZ}{{\rm Z}}
\newcommand{\rH}{{\rm H}}
\newcommand{\rX}{{\rm X}}
\newcommand{\rP}{{\rm P}}
\newcommand{\rh}{{\rm h}}
\newcommand{\rE}{{\rm E}}
\newcommand{\rT}{M}
\newcommand{\approxN}{\stackrel{\sN}{\approx}}
\newcommand{\np}{\newpage}
\newcommand{\dl}{[\![}
\newcommand{\dr}{]\!]}
\newcommand{\sg}{{\rm sign}}
\newcommand{\xto}{\Rightarrow}
\newcommand{\dto}{\Leftrightarrow}
\newcommand{\ex}{\exists}
\newcommand{\we}{\wedge}
\newcommand{\ew}{\vee}
\newcommand{\sheart}{\mbox{\tiny$\heartsuit$}}
\newcommand{\emp}{\varnothing}
\newcommand{\bce}{\begin{center}}
\newcommand{\ece}{\end{center}}
\newcommand{\sA}{\mathscr{A}}
\newcommand{\sB}{\mathscr{B}}
\newcommand{\sD}{\mathscr{D}}
\newcommand{\sE}{\mathscr{E}}
\newcommand{\sF}{\mathscr{F}}
\newcommand{\sG}{\mathscr{G}}
\newcommand{\sH}{\mathscr{H}}
\newcommand{\sK}{\mathscr{K}}
\newcommand{\sL}{\mathscr{L}}
\newcommand{\sM}{\mathscr{M}}
\newcommand{\sN}{\mathscr{N}}
\newcommand{\sP}{\mathscr{P}}
\newcommand{\sR}{\mathscr{R}}
\newcommand{\sS}{\mathscr{S}}
\newcommand{\sT}{\mathscr{T}}
\newcommand{\sU}{\mathscr{U}}
\newcommand{\RE}{{\rm Re}}
\newcommand{\IM}{{\rm Im}}
\newcommand{\od}{\overleftrightarrow{\partial}}
\newcommand{\euth}{$$------- \mbox{\Large~~edited up to here~~} -------$$}
\newcommand{\lb}{\big[\hspace{-3pt}\big[}
\newcommand{\rb}{\big]\hspace{-3pt}\big]}
\newcommand{\bcK}{{\boldsymbol{\cK}}}
\newcommand{\bcE}{{\boldsymbol{\cE}}}
\newcommand{\bcH}{{\boldsymbol{\cH}}}
\newcommand{\brE}{{\boldsymbol{\rm E}}}
\newcommand{\brH}{{\boldsymbol{\rm H}}}
\newcommand{\bphi}{{\boldsymbol{\phi}}}
\newcommand{\bPhi}{{\boldsymbol{\Phi}}}
\newcommand{\bPsi}{{\boldsymbol{\Psi}}}
\newcommand{\bPi}{{\boldsymbol{\Pi}}}
\newcommand{\bup}{{\boldsymbol{\Upsilon}}}
\newcommand{\tq}{{\tilde{q}}}
\newcommand{\dd}{\mathrm{d}}
\newcommand{\W}{\mathcal{W}}
\newcommand{\red}{\mathrm{red}}
\newcommand{\tP}{\widetilde {P}}
  \title{Geometrical particle models on null curves in $(2+1)$ dimensions: Hamiltonian formulation and integrability} 
 \author{Bahareh Azad}
 \email{bahareh.azad@uni-oldenburg.de}
\affiliation{Institut f\"{u}r Physik, Universit\"at Oldenburg, Postfach 2503, D-26111 Oldenburg, Germany}
 \author{Farhang Loran}
 \email{loran@iut.ac.ir}
 \affiliation{Department of Physics, Isfahan University of Technology, Isfahan 84156-83111, Iran}

 \author{Armen Nersessian}
\email{arnerses@yerphi.am}
\affiliation{Yerevan Physics Institute, 2 Alikhanian Brothers St., Yerevan  0036 Armenia}
\affiliation{Institute of Radiophysics and Electronics, Ashtarak-2, 0203, Armenia }
\affiliation{Bogoliubov Laboratory of Theoretical Physics, Joint Institute for Nuclear Research, 141980 Dubna, Moscow Region, Russia}

\begin{abstract}
We develop a Hamiltonian description of relativistic particles whose trajectories are null curves in three-dimensional Minkowski space and  {whose action is the integral of an arbitrary function $F(K)$ of the null torsion with respect to pseudo-arc length}. Using a moving frame, we formulate the higher-derivative dynamics as a first-order constrained system and distinguish the constant, linear, square-root and regular generic forms of $F$. Although the square-root and generic models have different constraint realizations, their reduced Hamiltonians admit a common description in terms of the local Legendre transform $F^*$.  At fixed Poincar\'e invariants, the nonlinear models reduce to a two-variable Hamiltonian system subject to a zero-energy constraint. We derive necessary and locally sufficient conditions for quadratic first integrals of this system. For a quadratic torsion Lagrangian with positive quadratic coefficient, we establish separability and obtain hyperelliptic quadratures. The square-root model admits an additional quadratic integral for a particular massless choice of parameters. We also revisit the linear torsion model, obtain its elliptic solution and examine the energy sign and completeness of its trajectories in a specified parameter range.
\end{abstract}

\maketitle
\setcounter{footnote}0
\setcounter{equation}{0}
\section{Introduction}
 
The search for Lagrangians describing massive and massless spinning
particles has a long history. The conventional approach supplements
space-time coordinates with auxiliary Grassmann or commuting variables
carrying spin degrees of freedom. A geometrical alternative encodes
these degrees of freedom in the higher derivatives of the trajectory
 {without enlarging the original space-time}.
For non-null curves in $D$-dimensional Minkowski space, the geometrical actions of interest take the form
\begin{equation}
 {\cal S}=\int {\cal L}(K_1,\ldots,K_N)|d\mathbf r|,\qquad N\leq D-1,
\label{gactions}
\end{equation}
where $K_I$ denote the reparametrization invariants
(extrinsic curvatures) of curves,
\begin{equation}
|K_I|=\frac{1}{\sqrt{|\dot{\mathbf r}^{\,2}|}}
\frac{\sqrt{|\det g_{I+1}\det g_{I-1}|}}{|\det g_I|},\qquad {\rm where}\qquad (g_I)_{ij}:=
\frac{d^i\mathbf r}{d\tau^i}\cdot
\frac{d^j\mathbf r}{d\tau^j},\quad
i,j=1,\ldots,I,\quad \det g_0=1 .
\end{equation}
%
Here $\tau$ is an arbitrary regular parameter and
$\dot{\mathbf r}=d\mathbf r/d\tau$.
The formula gives the magnitudes of the curvatures on regular Frenet
branches with non-degenerate osculating subspaces~\cite{postnicov}.

Early work on the geometry of spinning particles and strings stimulated the study of these systems~\cite{polyakov}.
Subsequent studies established connections between the geometry of trajectories, the constraint structure of the corresponding mechanical systems and the mass and spin of the particles \cite{misha,massless}. In particular,  {a
four-dimensional model of this type}
with Lagrangian ${\cal L}=cK_1$ describes a massless particle  {with
helicity $c$}  \cite{massless} and possesses
$W_3$ gauge symmetry \cite{rr}.
A higher-dimensional generalization of this model is given by the
action \cite{masslessAN}
\begin{equation}
{\cal S}=c \int{K}_N|d{\bf r}|, \quad N\leq \lfloor(D-2)/2\rfloor.
\label{action}\end{equation}
Within the family of actions linear in the curvatures, this model leads to an irreducible
representation of the Poincar\'e group. It describes massless particles with $N$ equal
little-group weights and all remaining weights zero. The system has $N+1$ gauge degrees
of freedom. Its classical solutions are spacelike curves with arbitrary $K_1,\ldots,K_N$.
The remaining curvatures satisfy $K_{N+a}=K_{N-a}$ for $a=1,\ldots,N-1$, and $K_{2N}=0$.
More general actions may describe reducible mass-spin spectra.
Nevertheless, these models can be useful in planar physics,
where spin can take arbitrary values. The moving-frame Hamiltonian formalism of Ref.~\cite{tmp} provides a systematic way to treat these actions. Its extensions to curved backgrounds and related models of spinning light are discussed in Refs.~\cite{Nersessian:2001ny,Aghamalyan:2010zz}.

Null curves require a separate geometrical treatment, since the ordinary
arc length vanishes identically. We adopt the signature $(+,-,\ldots,-)$.
For a null curve $\mathbf r(\tau)$ with nonvanishing spacelike acceleration,
the invariant pseudo-arc element is \cite{bonnor,FGL}
\begin{equation}
 ds:=\tilde s\,d\tau,\qquad
 \tilde s:=(-\ddot{\mathbf r}^{\,2})^{1/4}.
\label{nds}
\end{equation}
The corresponding class of geometrical actions in $D$ dimensions is
\begin{equation}
 {\cal S}=\int F(K_1,\ldots,K_{D-2})\,ds ,
\end{equation}
where $K_a$ are the Cartan curvatures. With
$\mathbf r^{(i)}:=d^i\mathbf r/ds^i$ and\footnote{ {Hereafter, Minkowski scalar products are denoted by juxtaposition.}}
\begin{equation}
 \Delta_n:=\det\big(\mathbf r^{(i)}\mathbf r^{(j)}\big)_{i,j=1}^n ,
\end{equation}
the Cartan curvatures on a regular branch are given by
\begin{equation}
 K_1:=K:=\frac12\left(\frac{d^3\mathbf r}{ds^3}\right)^2,
\label{3K}
\end{equation}
and 
\be 
 K_2^2:=|\Delta_4|\qquad (D\geq4),\qquad
 K_I^2:=\frac{\Delta_I\Delta_{I+2}}{\Delta_{I+1}^{\,2}},
 \qquad I=3,\ldots,D-2 .
\label{null-gram}
\ee
Appendix~\ref{app:arbitrary-parametrization} gives the corresponding expressions for an arbitrary parameter.

These are the formulas of Ref.~\cite{FGL} (Theorem 3.1 and Proposition
3.3), translated to our metric signature. For $I\geq2$ these expressions determine only the magnitudes. Signed curvatures require an orientation convention.
Since $\Delta_2=0$ and $\Delta_3=1$, the formula for $K_2$ is exceptional.
For an arbitrary parameter, $\Delta_n=\tilde s^{-n(n+1)}\det g_n$.
These formulas apply wherever the denominators are nonzero.
In three-dimensional Minkowski space there is only one Cartan curvature, \eqref{3K},
which we call the null torsion.

The simplest geometrical models on null curves in four- and three-dimensional Minkowski spaces were introduced in Refs.~\cite{ramos4,nr3}. They are given by the action 
\begin{equation}
 {\cal S}=2c\int ds,
\label{action0}
\end{equation}
where $ds$ is defined by \eqref{nds}. Their trajectories are null helices and their massive sectors obey a Majorana-like relation 
\begin{equation}
{\rm Spin}\times{\rm Mass }=c^2.
\label{majorana}\end{equation}

A preliminary Hamiltonian investigation of the model with a Lagrangian linear in the torsion of null curves in $(2+1)$-dimensional Minkowski space
\begin{equation}
 {\cal S}=2c\int(\epsilon+K)ds,
\label{action1}
\end{equation}
was presented in Ref.~\cite{nkk}. Unlike the constant model \eqref{action0}, this model possesses nontrivial internal dynamics even at fixed mass and spin, described by an effective one-dimensional mechanical system.
Subsequent work related lightlike spinning-particle trajectories to
reduction and zitterbewegung~\cite{KP99}. The extremals of the linear
model were classified in three dimensions~\cite{FGL02}, and the
four-dimensional analogue was studied in Ref.~\cite{FGL07}.
A deformation calculus for null Frenet--Serret frames~\cite{CGRnull}
complements the Hamiltonian treatment of non-null geometrical actions~\cite{CGRham}.
Moving-frame reduction was applied to linear curvature actions in
de Sitter space~\cite{MN08}.  {In three-dimensional Minkowski space} the linear model
was related to travelling waves of the KdV hierarchy~\cite{MN10}.
The Schwarzian derivative provides another way to reconstruct a null
curve from its torsion~\cite{Olszak15}. Related studies of spinning
particles describe cylindrical null curves on world sheets~\cite{KL17}
and lightlike anyon trajectories in a magnetic field~\cite{BKN23}.

Actions depending on an arbitrary function of the curvature of a null
curve in three dimensions were studied by variational methods
in Refs.~\cite{FGL04,Gim10}. The quadratic case was considered explicitly
in Ref.~\cite{FGL04}. Its relation to a stationary KdV system and the
integration of the equations of motion by elliptic and hyperelliptic
quadratures were established in Ref.~\cite{Gim10}. Here we approach
the problem through Hamiltonian reduction and  {derive canonical variables that separate the dynamics} for the quadratic model.

 {Our aim is to extend this geometrical Hamiltonian approach to the general class of models} on null curves in $(2+1)$-dimensional Minkowski space,
\begin{equation}
 {\cal S}=\int F(K)ds,
\label{generic}
\end{equation}
where $K$ is given by \eqref{3K}, and $F$ is an arbitrary function.
We first determine how the choice of $F$ affects the constraint structure.
We then identify the symplectic structure and dynamics common to the models
after elimination of the second-class constraints. We rewrite the
higher-derivative Lagrangian in first-order form using a moving frame
adapted to null curves and apply the Dirac procedure. We distinguish
four cases, namely constant $F$~\cite{nr3}, $F$ linear in $K$~\cite{nkk},
$F=c_0+\sqrt{2c_1K}$ and the regular generic case. The square-root model
requires separate treatment because its constraints differ from the generic ones.
For each nonconstant model we solve the second-class constraints and find the
reduced symplectic potential. In the positive-energy massive sector, one
canonical pair on the reduced phase space gives rise to the
spin term of a Poincar\'e orbit with mass $m$ and spin $\mathfrak s=\mathcal W/m$,
where $\mathcal W$ is the Pauli--Luba\'nski scalar. For nonlinear $F$, the
remaining dynamics is that of a constrained system with two degrees of freedom,
in which $F$ enters only through its Legendre transform. We derive conditions for its
quadratic first integrals, and apply them to the integrable model
\begin{equation}
F(K)=\frac{(K-c_1)^2}{4c_2}-c_0,\qquad c_2>0 .
\end{equation}
 {For the linear model \eqref{action1}, previously studied in Ref.~\cite{nkk},}
we give a
self-contained treatment and supplement the earlier Hamiltonian analysis with explicit elliptic solutions and a discussion of the relation between energy sign and completeness in pseudo-arc length. The quadratic model separates, and we also exhibit a special integrable sector of the square-root model.

The remainder of this section introduces our null-frame conventions.
Section~\ref{sec:ham} develops the general Hamiltonian formulation.
Sections~\ref{sec:case1}, \ref{sec:case2}, and \ref{sec:case3} treat the
linear, square-root, and regular generic models separately.
The last of these also discusses the common nonlinear internal
Hamiltonian and its quadratic integrals.  {Appendix~\ref{app:arbitrary-parametrization} collects curvature formulas for an arbitrary parametrization, while Appendix~\ref{a-proof} gives the derivation of the shift vector.}

\subsection*{Null frame in three dimensions}\label{sec:frame}
Throughout the paper we use a moving frame adapted to  {null curves}. The frame vectors satisfy
\begin{equation}
({\bf e}_{\pm}, {\bf e}_1)\;:\quad
{\bf e}_{\pm}{\bf e}_{\pm}={\bf e}_\pm{\bf e}_1 =0,\quad
{\bf e}_+{\bf e}_-=1,
\quad  {\bf e}^2_1 =-1 .
\label{mf}\end{equation}
The vector product is $(\mathbf a\times\mathbf b)^\mu=\epsilon^{\mu\nu\rho}a_\nu b_\rho$
with $\epsilon^{012}=\epsilon_{012}=1$, which gives
\begin{equation}
{\bf e}_+\times {\bf e}_-={\bf e}_1,\quad
{\bf e}_\pm\times {\bf e}_1=\pm{\bf e}_\pm .
\label{vect}\end{equation}
With these conventions, the pseudo-arc length $s$ and the torsion $K$ are
defined through the Frenet equations
\begin{equation}
\frac{d{\bf r}}{ds}={\bf e}_+,
\quad \frac{d{\bf e}_+}{ds}={\bf e}_1,
\quad\frac{d{\bf e}_1}{ds}=K {\bf e}_+ +{\bf e}_-,
\quad \frac{d{\bf e}_-}{ds}=K{\bf e}_1 .
\label{ff}\end{equation}
Therefore,
\begin{equation}
\tilde{s}=\sqrt{-{\dot{\bf e}}^2_+}=\dot{\mathbf{e}}_1\mathbf{e}_+,
\qquad 2K=\left(\frac{d{\bf e}_1}{ds}\right)^2,
\label{pa}\end{equation}
and in what follows we use the notation
\be
\dot{\;} :=\frac{d}{d\tau} ,\qquad \frac{d}{ds}=\frac{d}{{\tilde s}d\tau}.
\ee

The three independent coordinates $(\sigma,\varphi,\ell)$ of the
future-directed oriented null frame may be chosen as
\be
 \mathbf e_+=e^\sigma\mathbf n_+,\quad
 \mathbf e_1=\mathbf u+\ell\mathbf e_+,\quad
 \mathbf e_-=e^{-\sigma}\mathbf n_-+\ell\mathbf u+
                 \tfrac12\ell^2\mathbf e_+,\label{e-=}
\ee
where
\be 
 \mathbf n_\pm=\frac1{\sqrt2}(1,\pm\cos\varphi,\pm\sin\varphi),\quad
 \mathbf u=(0,-\sin\varphi,\cos\varphi),\quad
 \mathbf n_\pm^2=\mathbf n_\pm\mathbf u=0,\quad
 \mathbf n_+\mathbf n_-=-\mathbf u^2=1 .
\ee
Geometrically, $\varphi$ specifies the
spatial direction of $\mathbf e_+$, $\sigma$ rescales the null pair,
and $\ell$ parametrizes a null rotation. Differentiation yields
\be
 \mathbf e_-\dd\mathbf e_+
 =\dd\sigma-\frac{\ell e^\sigma}{\sqrt2}\dd\varphi,
\quad
 \mathbf e_1\dd\mathbf e_+
 =-\mathbf e_+\dd\mathbf e_1
 =-\frac{e^\sigma}{\sqrt2}\dd\varphi,
 \quad
 \mathbf e_-\dd\mathbf e_1
 =\dd\ell+\ell\dd\sigma-
 \frac{e^{-\sigma}+\tfrac12\ell^2e^\sigma}{\sqrt2}\dd\varphi .
 \label{minus-d-1}
\ee

\section{Hamiltonian formulation}\label{sec:ham}
We develop the Hamiltonian formulation of the action \eqref{generic} on a branch
with $F'\neq 0$. Equations \eqref{ff} and \eqref{pa} allow us to write a
variationally equivalent Lagrangian involving only first derivatives.
\be
L={\tilde s} F\left(\frac{\dot{\mathbf{e}}_1^2}{2{\tilde s}^2}\right)+\mathbf{p}(\dot{\mathbf{r}}-{\tilde s}\mathbf{e}_+)+
\mathbf{p}_+(\dot{\mathbf{e}}_+-{\tilde s}\mathbf{e}_1)-{\tilde s}\sum_{i,j=+,1}d_{ij}(\mathbf{e}_i\mathbf{e}_j-\eta_{ij}),
\label{Ltors}\ee
where ${\tilde s}, d_{ij}, \mathbf{r}, \mathbf{p}, \mathbf{p}_+,\mathbf{e}_{+},\mathbf{e}_{1}$
are independent variables, and $\eta_{++}=\eta_{+1}=0$, $\eta_{11}=-1$. The
variable $\tilde s$ is treated as independent and plays the role of an einbein,
reflecting the reparametrization invariance of the action.

We introduce the momentum conjugate to $\mathbf e_1$,
\be
\mathbf{p}_1=\frac{\partial L}{\partial\dot{\mathbf{e}}_1}=F'(K)\frac{\dot{\mathbf{e}}_1}{{\tilde s}}, \qquad {\rm where}\quad K=\frac{\dot{\mathbf{e}}^2_1}{2{\tilde s}^2} .
\ee
Comparing this expression with the Frenet equations \eqref{ff},  {we obtain}
\be
\mathbf{p}_1\mathbf{e}_1\approx 0, \qquad \mathbf{p}_1\mathbf{e}_+=F'(K),\qquad \mathbf{p}_1^2=2F'^2(K)K.
\label{genc}\ee
These relations yield the following expression for the torsion in terms of
$\mathbf{p}_1$ and $\mathbf{e}_+$,
\be
K=\frac{\mathbf{p}^2_1}{2(\mathbf{p}_1 \mathbf{e}_+)^2}.
\label{torsion0}\ee
On the nonconstant branches considered below, we assume $F^\prime\neq0$ when using \eqref{torsion0}. We distinguish four cases.
\begin{enumerate}
\item {\sl Case 0.} $F=\text{const}$. This case corresponds to the action
\eqref{action0}, which is thoroughly studied in \cite{nr3}.

\item {\sl Case 1.} $F'=\text{const}$. This case, previously studied in
\cite{nkk}, corresponds to the system \eqref{action1}, whose Lagrangian is a
linear function of the torsion,
\be
 F\equiv F_1= c_0+c_1K,\qquad c_1\neq 0.
\label{case1}\ee
With this choice the relations \eqref{genc} yield the constraints
\be
\phi_{11}\equiv\mathbf{p}_1\mathbf{e}_1\approx 0,\quad \phi_{1}\equiv\mathbf{p}_1\mathbf{e}_+-c_1\approx 0,
\label{c1}\ee
and the following expression for the torsion,
\be
K=\frac{\mathbf{p}^2_1}{2c^2_1} .
\label{kl}\ee
Although this system was studied in \cite{nkk}, for the sake of completeness
we treat it in detail in Section~\ref{sec:case1}.

\item {\sl Case 2.} $(F')^2K=\text{const}$. This case corresponds to the Lagrangian
\be
  F\equiv F_2=c_0+  \sqrt{2 c_1 K}, \qquad {\rm where}\quad  {\rm sgn}\;{c_1}={\rm sgn}\; {K},
\label{case2}\ee
so that the square root is real. The relations \eqref{genc} result in the
constraints
\be
\phi_{11}\equiv\mathbf{p}_1\mathbf{e}_1\approx 0,\quad \phi_{1}\equiv\mathbf{p}_1^2-c_1 \approx 0,
\label{c2}\ee
and in the following expression for the torsion,
\be
 K =\frac{c_1 }{2(\mathbf{p}_1\mathbf{e}_+)^2} .
\label{K2}\ee

\item {\sl Case 3.} $F\neq F_1,F_2$.  {In this case we obtain the constraints}
\be
\phi_{11}:= \mathbf{p}_1\mathbf{e}_1\approx 0,\quad
\phi_{1}:=\mathbf{p}_1^2-2(\mathbf{p}_1\mathbf{e}_+)^2 R(\mathbf{p}_1\mathbf{e}_+) \approx 0,\qquad {\rm where}\quad R(F'(k))=k .
\label{c3}\ee
Here $R$ is the inverse function of $F'$, which exists locally if
$F''\neq0$. The inverse $A_F$ additionally requires $F'(F'+2KF'')\neq0$. Singular points require a separate analysis. The torsion can be expressed both in terms of $\mathbf{p}^2_1/2$ and
in terms of $\mathbf{p}_1\mathbf{e}_+$,
\be
K=R\left(\mathbf{p}_1\mathbf{e}_+\right) =A_F\Big(\frac{\mathbf{p}_1^2}{2}\Big),\qquad {\rm where}\qquad A_F(F'^2(k)k)=k .
\label{kp}\ee
\end{enumerate}

With these expressions at hand, we can transform \eqref{Ltors} into a
first-order Lagrangian. To this end we add to \eqref{Ltors} the constraints
$\phi_{11},\phi_{1}$ (given by \eqref{c1}, \eqref{c2} or \eqref{c3} for
Cases 1, 2 and 3, respectively), multiplied by Lagrange multipliers, and replace the
first term by its Legendre dual,
\be
{\tilde s} F\left(\frac{\dot{\mathbf{e}}_1^2}{2{\tilde s}^2}\right)\quad
\to \quad \mathbf{p}_1\dot{\mathbf{e}}_1-{\tilde s} h\left({\mathbf{p}^2_1}\right),
\ee
with
\be
 h\left({\mathbf{p}^2_1}\right)=\left[
  \mathbf{p}_1\frac{d\mathbf{e}_1}{ds}- F\left(\frac12\left(\frac{{d \mathbf{e}}_1}{ {ds}  }\right)^2\right)\right]_{\mathbf{p}_1=\tilde s\frac{\partial F}{\partial\dot{\mathbf{e}}_1}}=
  \left\{\begin{array}{cc}
 \frac{\mathbf{p}^2_1}{2c_1}-c_0,& {\rm  Case}\; 1\\
 -c_0, & {\rm  Case}\;  2 \\
2F'(K)K-F(K), &
{\rm  Case}\; 3
 \end{array}\right.
 \label{h-def}
 \ee
where, in Case~3, $K=A_F(\mathbf p_1^2/2)$ on a locally invertible branch (the second expression in \eqref{kp}).

Hence we arrive at the following first-order Lagrangian, which is variationally
equivalent to \eqref{Ltors},
\be
L=\mathbf{p}\dot{\mathbf{r}}+\mathbf{p}_+\dot{\mathbf{e}}_++\mathbf{p}_1\dot{\mathbf{e}}_1
-{\tilde s}\Big[\mathbf{p}\mathbf{e}_++\mathbf{p}_+\mathbf{e}_1+h(\mathbf{p}^2_1)
+\lambda_{11}\phi_{11}+\lambda_{1}\phi_1+\sum_{i,j=+,1}d_{ij}(\mathbf{e}_i\mathbf{e}_j-\eta_{ij})\Big],
\ee
where ${\bf r}, {\bf p}, {\bf p}_{+},{\bf p}_1,{\bf e}_{i},{\tilde{ s}} ,d_{ij}, \lambda_1,\lambda_{11}$
are independent variables, while $\eta_{++}= \eta_{1+}=0$, $\eta_{11}=-1$.

This Lagrangian immediately yields the constrained Hamiltonian system
$(T^*\mathbf{R}^{9},\omega,\mathcal{H})$, defined by the symplectic structure
and Hamiltonian
\begin{equation}
\begin{array}{c}
\omega=d{\bf p}\wedge d{\bf r}+d{\bf p}_+\wedge d{\bf e_+}+
d{\bf p}_1\wedge d{\bf e}_1,\\
{\cal H}={\tilde s}\left[\phi_0 +
\lambda_1\phi_1 +\lambda_{11}\phi_{11}+\sum_{i,j=+,1}d_{ij}u_{ij}\right],
\end{array}
\label{0}\end{equation}
and by the primary constraints
\bea
\label{uij}
&&u_{ij}={\bf e}_i{\bf e}_j-\eta_{ij}\approx 0, \\
\label{phi0}
&&\phi_0= {\bf p}{\bf e}_+
+{\bf p_+}{\bf e}_1 +h({\bf p}_1^2) \approx 0,\\
\label{phi11}
&&\phi_{11}={\bf p}_1{\bf e}_1\approx 0,\\
\label{phi1}
&& \phi_1= \left\{ \begin{array}{cc}
 \mathbf{p}_1\mathbf{e}_+ -{ c_1} \approx 0,& {\rm  Case}\; 1\\
\mathbf{p}_1^2-c_1\approx 0 , & {\rm  Case}\;  2 \\
 \mathbf{p}_1^2 -2(\mathbf{p}_1\mathbf{e}_+)^2 R(\mathbf{p}_1\mathbf{e}_+) \approx 0 ,&
{\rm  Case}\; 3
 \end{array}\right.
\label{cg}
\eea
The Lorentz generator is
\be
    {\bf J}:={\bf p}\times {\bf r} +
   {\bf p}_+\times {\bf e}_+ +{\bf p}_1\times {\bf e}_1 .
  \label{J} \ee
The Poincar\'e invariants are the mass $m$, with $m^2=\mathbf p^2$, and the
Pauli--Luba\'nski scalar $\mathcal W=\mathbf p\,\mathbf J$.

Applying the Dirac procedure to this system, we obtain the secondary
constraints and fix some of the Lagrange multipliers. We do this in the
following sections for Cases 1, 2 and 3. Throughout, the statement that
$\phi_0$ is first class on the second-class surface refers to the Dirac
bracket. In the original phase space the generator includes the constraint
terms with the multipliers fixed by consistency.

\section{Case 1: the model linear in the torsion}\label{sec:case1}
In this section we study {\sl Case 1}, in which the Lagrangian is the linear function \eqref{case1} of the torsion.
 {The Dirac procedure yields the secondary constraint}
\be
\phi_{++}={\bf p}_+{\bf e}_+\approx 0,
\label{phi++}
\ee
and the following values of the Lagrange multipliers:
\begin{equation}
\lambda_{11}=0,\quad \lambda_{1}=\frac{1}{c_1}\left(\mathbf{p}_+\mathbf{e}_1-\mathbf{p} \mathbf{e}_+\right),\quad
   d_{11}= \frac12 \left({\bf p}{\bf e}_+-{\bf p}^2_1/c_1\right).
\end{equation}
The multipliers $d_{1+}$ and $d_{++}$ remain undetermined. Consequently, the constraints $u_{1+}$ and $u_{++}$ generate gauge transformations.
 {We may therefore impose the gauge-fixing conditions} 
\be
\phi_+:=-c_1\lambda_1=\mathbf{p}\mathbf{e}_+-\mathbf{p}_+\mathbf{e}_1\approx 0,\qquad
\Phi_{+1} :={\mathbf{p}_+\mathbf{p}_1} \approx 0,\label{Phi+1} 
\ee
whose consistency implies 
\be
d_{ 1+}= \mathbf{p}{\bf e}_{1} -\frac{\mathbf{p}_+\mathbf{p}_1}{2c_1},\qquad
d_{++}= -\frac{\mathbf p\,\mathbf p_1+\mathbf p_+^2+5(\mathbf p_+\,\mathbf e_1)^2-2c_0\,\mathbf p_+\,\mathbf e_1}{2c_1}.
\ee

We take the following eight constraints and gauge-fixing conditions as the second-class set:
\begin{equation}
\chi_A=
(u_{++},u_{+1},u_{11},
\phi_1,\phi_{11},\phi_{++},\phi_+,\Phi_{+1}),
\end{equation}
given by equations \eqref{uij}, \eqref{phi11}, \eqref{phi1}, \eqref{phi++} and \eqref{Phi+1}.  
The determinant of the Poisson-bracket matrix is $\det {\mathscr C}^{(1)}=16\,c_1^4$.
Hence, since  $c_1\neq0$, this matrix is nonsingular on the second-class surface.
On this second-class surface we have
$\mathbf p_+\,\mathbf e_+=0$ and
$\mathbf p_+\,\mathbf e_1=\mathbf p\,\mathbf e_+$.
In particular,
$\mathbf p_+^2=-(\mathbf p\,\mathbf e_+)^2$.
The remaining constraint \eqref{phi0}, which is first class, takes the form
\begin{equation}
\phi_0=c_1K+2\mathbf p\,\mathbf e_+-c_0\approx0,
\label{phi0-linear-K}
\end{equation}
where $K$  is defined by \eqref{kl}.
Thus, on the full constraint surface,
\begin{equation}
K=\frac{c_0-2\mathbf p\,\mathbf e_+}{c_1}.
\label{k1a}
\end{equation}
The multipliers can consequently be written as
\begin{equation}
d_{11}=\frac12(5\mathbf p\,\mathbf e_+-2c_0),\qquad
d_{1+}=\mathbf p\,\mathbf e_1,\qquad 
d_{++}=\frac{(c_0-2\mathbf p\,\mathbf e_+)\,
\mathbf p\,\mathbf e_+}{c_1}
-\frac{\mathbf p\,\mathbf p_1}{2c_1}.
\label{dij-linear}
\end{equation}
Here the Hamiltonian \eqref{0} contains the off-diagonal contribution
$2d_{1+}u_{1+}$, since its sum includes both $(1,+)$ and $(+,1)$.

The equations of motion are conveniently written in terms of the
pseudo-arc length $s$ 
 \be
 \frac{d\mathbf r}{ds}=\mathbf e_+,\qquad
\frac{d\mathbf e_+}{ds}=\mathbf e_1,\qquad 
\frac{d\mathbf e_1}{ds}=\frac{\mathbf p_1}{c_1},\qquad \frac{d\mathbf p_1}{ds}=-\mathbf p_+-2d_{1+}\mathbf e_+-2d_{11}\mathbf e_1,\label{linear-frame-motion}
\ee
\be \frac{d\mathbf p_+}{ds}=-\mathbf p-2d_{1+}\mathbf e_1-2d_{++}\mathbf e_+,
\qquad
\frac{d\mathbf p}{ds}=0.
\label{linear-momenta-motion}
\ee
These equations imply conservation of the Lorentz generator \eqref{J}, $\frac{d\mathbf{J}}{ds}=0$, and the momentum $\mathbf p$.

Comparing the first three equations in \eqref{linear-frame-motion} with
the Frenet equations \eqref{ff}, we identify the remaining frame vector:                               
\begin{equation}
 {\bf e}_-:= \frac{\mathbf p_1}{c_1}-K\mathbf e_+
\approx\frac{\mathbf p_1}{c_1}
+\frac{2\mathbf p\,\mathbf e_+-c_0}{c_1}\mathbf e_+ 
\;: \quad {\bf e}_-^2=0,\quad {\bf e}_-{\bf e}_+ =1,\quad  {\bf e}_-{\bf e}_1 =0.
\label{e-}\end{equation}
The fourth equation in \eqref{linear-frame-motion} then gives the last
Frenet equation in \eqref{ff}, since the constraints and gauge conditions
imply $\mathbf p_+=-(\mathbf p\,\mathbf e_+)\mathbf e_1$.
%
%
%
%

To analyse \eqref{linear-momenta-motion}, we decompose the conserved momentum in the Frenet frame,
\begin{equation}
\mathbf p=q\,\mathbf e_--\pi\,\mathbf e_1+x\,\mathbf e_+,
\label{p-decompose}
\end{equation}
where
\begin{equation}
q:=\mathbf p\,\mathbf e_+,\qquad
\pi:=\mathbf p\,\mathbf e_1,\qquad
x:=\mathbf p\,\mathbf e_-.
\label{p-components}
\end{equation}
The momenta $\mathbf p_+$ and $\mathbf p_1$ can likewise be expressed as
\begin{equation}
\mathbf p_+=-q\mathbf e_1,\qquad
\mathbf p_1=c_1(\mathbf e_-+K\mathbf e_+)
\approx c_1\mathbf e_-+(c_0-2q)\mathbf e_+.
\label{p1-def-1}
\end{equation}
Indeed, $\phi_{++}=0$ eliminates the $\mathbf e_-$ component of
$\mathbf p_+$, $\Phi_{+1}=0$ its $\mathbf e_+$ component, and
$\phi_+=0$ fixes its $\mathbf e_1$ component. For $q\neq0$, eliminating $\mathbf e_-$ in \eqref{p1-def-1} gives
\begin{equation}
\mathbf p_1\approx\frac{c_1}{q}
\left[\mathbf p+\pi\mathbf e_1
+\frac{(c_0-2q)q-c_1x}{c_1}\,\mathbf e_+\right].
\label{linear-p1-eliminated}
\end{equation}
The multipliers \eqref{dij-linear} then simplify to
\begin{equation}
d_{11}=\frac{5q}{2}-c_0,\qquad
d_{1+}=\pi,\qquad
d_{++}=\frac{q(c_0-2q)}{2c_1}-\frac{x}{2}.
\label{linear-dij-q}
\end{equation}
Substituting \eqref{p1-def-1} in the Lorentz generator \eqref{J} we obtain
\begin{equation}
\mathbf J=\mathbf p\times\mathbf r+(q+c_1K)\mathbf e_+-c_1\mathbf e_-
\approx\mathbf p\times\mathbf r+(c_0-q)\mathbf e_+-c_1\mathbf e_-.
\label{J-1}
\end{equation}
Consequently, the two Poincar\'e invariants are
\begin{equation}
m^2:=\mathbf p^2=2qx-\pi^2,\qquad
\W:=\mathbf p\,\mathbf J=(q+c_1K)q-c_1x
\approx(c_0-q)q-c_1x.
\label{casimirs-1}
\end{equation}
For $q\ne0$ the corresponding expressions on the full constraint surface are
\begin{equation}
x=\frac{m^2+\pi^2}{2q},\qquad
\W=(c_0-q)q-\frac{c_1(m^2+\pi^2)}{2q},\qquad
\mathbf J=\mathbf p\times\left(\mathbf r+\frac{c_1}{q}\mathbf e_1\right)
+\frac{\W}{q}\mathbf e_+ .
\label{linear-casimirs-q}
\end{equation}

%
We now restrict the symplectic potential to the second-class constraint surface $\chi_A\approx 0$. We start from
\begin{equation}
\Theta
=
\mathbf p\,\dd\mathbf r
+\mathbf p_+\,\dd \mathbf e_+
+\mathbf p_1\,\dd \mathbf e_1.
\label{sympot}\end{equation}
On the second-class surface, \eqref{p1-def-1} gives, 
\begin{align}
\Theta_{\rm red}
&=
\mathbf p\,\dd\mathbf r
-q \mathbf e_1\,\dd \mathbf e_+
+(c_1\mathbf e_-+c_1K \mathbf e_+)\,\dd \mathbf e_1\approx \mathbf p\,\dd\mathbf r
+c_1\mathbf e_-\,\dd \mathbf e_1
+(c_1K+q)\mathbf e_+\,\dd \mathbf e_1.
\end{align}
Using \eqref{minus-d-1}, we obtain, up to the exact one-form $c_1\,\dd\ell$,
\begin{align}
\Theta_{\rm red}
&=
\mathbf p\,\dd\mathbf r
+c_1\ell\,\dd\sigma
+
\frac{
(c_1K+q)e^\sigma
-c_1e^{-\sigma}
-\frac12c_1\ell^2e^\sigma
}{\sqrt2}\,\dd\varphi.
\end{align}
This suggests introducing the momenta
\begin{equation}
P_\sigma:=c_1\ell,\qquad
P_\varphi:=\frac{(c_1K+q)e^\sigma-c_1e^{-\sigma}-\tfrac12c_1\ell^2e^\sigma}{\sqrt2}.
\label{p-sigma-def-1}
\end{equation}

Up to an exact differential, the reduced symplectic potential is then
$\Theta_{\rm red}=\mathbf p\,\dd\mathbf r+P_\sigma\dd\sigma+P_\varphi\dd\varphi$, so that
\begin{equation}
\omega_{\rm red}=\dd\mathbf p\wedge\dd\mathbf r +\dd P_\sigma\wedge\dd\sigma+\dd P_\varphi\wedge\dd\varphi .
\label{w-red-case-1}
\end{equation}
Solving \eqref{p-sigma-def-1} for $c_1K$ and using \eqref{p-components},
\eqref{e-=}, we introduce
\begin{equation}
C(\varphi):=\sqrt2\,\mathbf{p}\,\mathbf{n}_+=p_0+p_1\cos\varphi+p_2\sin\varphi,
\label{C-of-varphi}
\end{equation}
and obtain
\begin{equation}
q=\frac{e^\sigma}{\sqrt2}\,C,\qquad
\pi=C'+\frac{P_\sigma}{c_1}\,q,\qquad
x=\frac{e^{-\sigma}}{\sqrt2}\,(2p_0-C)+\frac{P_\sigma}{c_1}\,C'+\frac{P_\sigma^2}{2c_1^2}\,q,
\qquad 
c_1K=\sqrt2\,e^{-\sigma}P_\varphi+\frac{P_\sigma^2}{2c_1}+c_1e^{-2\sigma}-q .
\end{equation}
The reduced Hamiltonian is $H_{\rm red}:=\tilde s\,\phi_0$, where  
\begin{equation}
\phi_0=\sqrt2\,e^{-\sigma}P_\varphi+\frac{P_\sigma^2}{2c_1}+c_1e^{-2\sigma}+q-c_0\approx 0 .
\label{phi0-sigma}
\end{equation}
Here $p_\mu$ are covariant components and a prime on $C$ denotes
differentiation with respect to $\varphi$ at fixed $\mathbf p$.
We keep the momentum dependence of the transformation explicit until
we restrict to fixed $\mathbf p$. On the patch $q\ne0$ we replace
$(\sigma,P_\sigma)$ by $(\pi,y)$, where
\begin{equation}
y:=\frac{c_1}{q},\qquad
\sigma=\ln\frac{\sqrt2\,q}{C},\qquad
P_\sigma=y\,(\pi-C') .
\end{equation}
Using $\dd\sigma=-\dd y/y-\dd C/C$ and
$\dd C=C'\dd\varphi+\sqrt2\,\mathbf n_+\,\dd\mathbf p$, we obtain
\begin{equation}
P_\sigma\dd\sigma+P_\varphi\dd\varphi
=-\pi\,\dd y+\tP\,\dd\varphi+\dd(yC')-y\Big[\frac{\sqrt2(\pi-C')}{C}\,\mathbf n_++\mathbf u\Big]\, d\mathbf p ,\qquad
\tP:=P_\varphi-\frac{y}{C}\bigl[CC''+\pi C'-C'^2\bigr],
\end{equation}
and therefore $
\Theta_{\rm red}=\mathbf p\,  d\mathbf r^\prime -\pi\,dy+\tilde P\,d\varphi$
up to the exact form $\dd(yC'-y\pi)=-c_1\,\dd\ell$, which cancels the term omitted above. Here $\mathbf r^\prime=\mathbf r +y\,\mathbf e_1$.  

At fixed $\mathbf p$ the internal symplectic form is
\begin{equation}
\omega=\dd y\wedge\dd\pi+\dd\tP\wedge\dd\varphi .
\end{equation}
Thus $(\pi,y)$ and $(\varphi,\tP)$ are canonical pairs, $\{\pi,y\}=\{\varphi,\tP\}=1$.
In these variables, using $C''=p_0-C$ and $2CC''-C'^2+C^2=m^2$, the constraint
\eqref{phi0-sigma} reads
\begin{equation}
\phi_0=\frac{y^2(\pi^2+m^2)}{2c_1}+\frac{y\,C(\varphi)\,\tP}{c_1}+\frac{c_1}{y}-c_0 .
\end{equation}
A direct computation using \eqref{casimirs-1} shows that
\begin{equation}
C(\varphi)\,\tP=\W,
\end{equation}
identically. Hence $C(\varphi)\,\tP$ is a constant of motion, and $\phi_0$ depends on
$(\varphi,\tP)$ only through it. Replacing $C(\varphi)\,\tP$ by $\W$ leaves a one-degree-of-freedom system with
$\omega_{\rm eff}=\dd y\wedge\dd\pi$ and the first-class constraint
\begin{equation}
\phi_0=\frac{y^2}{c_1}\,H_{\rm eff}\approx0,\qquad
H_{\rm eff} :=\frac{\pi^2+m^2}{2}+\frac{\W}{y}+\frac{c_1}{y^2}\Big(\frac{c_1}{y}-c_0\Big)=\frac{\pi^2+m^2}{2}+\frac{\W q}{c_1}+\frac{q^2}{c_1}(q-c_0),
\label{Reduced-H-case-1}
\end{equation}
where $q=c_1/y$.

 Using $\{\pi,y\}=\{\varphi,\tP\}=1$, we get the following equations of motion
\be 
\frac{\dd y}{\dd s}=-\frac{y^2}{c_1}\,\pi, \qquad
\frac{\dd \pi}{\dd s}=\frac{y(\pi^2+m^2)}{c_1}+\frac{\W}{c_1}-\frac{c_1}{y^2},\qquad
\frac{\dd \varphi}{\dd s}=\frac{y\,C(\varphi)}{c_1}, \qquad
\frac{\dd \tP}{\dd s}=-\frac{y\,C'(\varphi)}{c_1}\,\tP,
\ee
which preserve $C\tP=\W$.

In terms of $q=c_1/y$, these equations read
\begin{equation}
\frac{\dd q}{\dd s}=\pi,\qquad
\frac{\dd \pi}{\dd s}=\frac{\pi^2+m^2}{q}+\frac{\W}{c_1}-\frac{q^2}{c_1},\qquad
\frac{\dd\varphi}{\dd s}=\frac{C(\varphi)}{q},\qquad\frac{\dd \tP}{\dd s}=-\frac{ C'(\varphi)}{q}\,\tP.
\label{linear-q-pi}\end{equation}


Equations \eqref{Reduced-H-case-1} and \eqref{linear-q-pi} give
\begin{equation}
\left(\frac{dq}{ds}\right)^2=\mathcal P_3(q),\qquad
\frac{d^2q}{ds^2}=\frac12\mathcal P_3'(q),\qquad
\mathcal P_3(q):=-\frac{2q^3}{c_1}
+\frac{2c_0q^2}{c_1}-\frac{2\W q}{c_1}-m^2 .
\label{elliptic}
\end{equation}
This gives the quadrature
\begin{equation}
s-s_0=\pm\int_{q_0}^{q(s)}
\frac{d\bar q}{\sqrt{\mathcal P_3(\bar q)}} ,\qquad q_0:=q(s_0).
\label{linear-quadrature}
\end{equation}

For a generic nonconstant solution, the change of variable
\begin{equation}
u:=\frac{c_0/3-q}{2c_1}
=\frac14\left(K-\frac{c_0}{3c_1}\right),
\label{linear-weierstrass-variable}
\end{equation}
yields the standard Weierstrass equation
\begin{equation}
\left(\frac{du}{ds}\right)^2=4u^3-g_2u-g_3,\qquad
g_2:=\frac{1}{c_1^2}\left(\frac{c_0^2}{3}-\W\right),\qquad
g_3:=\frac{1}{4c_1^2}\left[m^2+
\frac{2c_0(9\W-2c_0^2)}{27c_1}\right].
\label{linear-weierstrass-invariants}
\end{equation}
Thus, on a suitable branch,
\begin{equation}
q(s)=\frac{c_0}{3}-2c_1\wp(s-s_*;g_2,g_3),\qquad
K(s)=\frac{c_0}{3c_1}+4\wp(s-s_*;g_2,g_3),
\label{linear-weierstrass-solution}
\end{equation}
where $\wp$ denotes the Weierstrass elliptic function, and the phase $s_*$ and the branch are chosen according to the initial
conditions.  
When the cubic has a repeated root the elliptic curve degenerates
and the corresponding nonconstant solutions are elementary;
constant solutions must also satisfy \eqref{linear-q-pi}.
The Casimir invariants therefore determine the cubic governing the
curvature evolution, while the initial data determine the solution branch.

For timelike $\mathbf p$, $q=\mathbf p\,\mathbf e_+$ never vanishes, since a timelike
vector has non-zero scalar product with any non-zero null vector. Thus $q$ has a
fixed sign along each solution; for future-directed $\mathbf e_+$ it is the sign of
$p^0$. For $c_1=0$ (Case 0) one has $q=c_0/2$, so the sign of $p^0$ is fixed, and since
$\mathbf p$ is conserved no solution moves between the two sheets, exactly as for
an ordinary relativistic particle. The equations place no restriction on
$\mathbf p^2$; for $\mathbf p^2<0$ the energy has no definite sign. In the $c_1=0$
model the mass shell is imposed by hand to obtain one-particle states~\cite{nr3},
and the tachyonic sector is discarded in four dimensions~\cite{ramos4}.
The disconnected energy sheets alone do not establish stability against interactions or exclude an Ostrogradsky instability. Such questions require a separate analysis of the constrained system \cite{Ostro,WoodardTheorem}.

For  $c_1\neq0$, $q=\tfrac12(c_0-c_1K)$ is dynamical. Take $c_0>0$, $\W>0$, $\mathbf p^2>0$.
Write $g(q)=q\,(q^2-c_0q+\W)$, so that $\mathcal P_3=-\frac{2}{c_1}g(q)-m^2$.
Since $\mathcal P_3(0)=-m^2<0$, the two signs of $q$ are separated by a forbidden
region, and the sheets stay disconnected.
\begin{itemize}
\item For $c_1<0$ there are no solutions with $q<0$, because $g<0$ there. All
solutions have $p^0>0$. The unbounded branch has $q\to+\infty$; for
$\W<c_0^2/4$ and small $m^2$ there is in addition a bounded band
inside $(0,r_1)$, where $r_{1,2}>0$ are the roots of $q^2-c_0q+\W=0$.
\item For $c_1>0$ there is an unbounded branch $q\to-\infty$, with $p^0<0$. For
$\W<c_0^2/4$ and sufficiently small $m^2$ there is also a bounded band contained
in $(r_1,r_2)$, on which $q$ and hence $K$ oscillate periodically and $p^0>0$.
\end{itemize}
Along every unbounded branch $|\dd q/\dd s|\sim \sqrt{2/|c_1|}\,|q|^{3/2}$, so $K\to\infty$ at finite
pseudo-arc $s$, and these solutions are incomplete. In this range of parameters
negative energy therefore appears only for $c_1>0$, and only on solutions that
are incomplete in $s$. This follows from the form of the cubic. We have not
analysed other signs of $c_0$, $\W$ or $\mathbf p^2$.

\subsection*{The pair \texorpdfstring{$(\varphi,\tP)$}{(phi, P tilde)} as a spin term}
\label{sec:spin-term}

In the massive sector, the transverse frame
\begin{equation}
 \mathbf E_1=\mathbf e_1-\frac{\pi}{q}\mathbf e_+,\qquad
 \mathbf E_2=\frac{m}{q}\mathbf e_+-\frac{\mathbf p}{m}
\label{massive-frame}
\end{equation}
obeys $\mathbf p\mathbf E_a=0$ and
$\mathbf E_a\mathbf E_b=-\delta_{ab}$. 
The shift vector below is proportional to
$\mathbf E_1$.

At fixed $m$ and $\W$, a shift of $\mathbf r'$ and the addition of an exact
form allow us to express the spin contribution in terms of $\mathbf p$ alone,
\begin{equation}
\mathbf p\,\dd \mathbf r'+\tP\,\dd\varphi
=\mathbf p\,\dd \mathbf X+\Theta_s+\dd(\dots),\qquad
\Theta_s=\frac{\W}{m^2}\,\frac{p_0\,(p_1\dd p_2-p_2\dd p_1)}{p_1^2+p_2^2},
\label{spin-primitive}
\end{equation}
where $\mathbf X=\mathbf r'+\mathbf a$ and,  as shown in Appendix~\ref{a-proof}, 
    \be
    \mathbf a:=\frac{\W}{m^2}\left(\mathbf e_1-\frac{\pi}{q}\mathbf e_+\right),\qquad \mathbf p \mathbf a=0 .
    \label{a-vec} 
    \ee 
Here $m$ and $\W$ are held fixed, and we work on the positive-energy massive sheet $m^2>0$, $p_0>0$, where $C(\varphi)>0$.
The one-form $\Theta_s$ is a primitive of the Souriau spin term,
\begin{equation}
\dd\Theta_s=\frac{\W}{2m^4}\,\epsilon^{\mu\nu\alpha}\,p_\mu\,\dd p_\nu\wedge\dd p_\alpha=\frac{\W}{2m^4} (\mathbf p\times \dd\mathbf p)\wedge \dd\mathbf p  ,
\label{spin-term}
\end{equation}
so that
\[
\dd \mathbf p\wedge\dd \mathbf r'+\dd\tP\wedge\dd\varphi=\dd \mathbf p\wedge\dd \mathbf X+\dd\Theta_s .
\]

To see this, put $\fs:=\W/m$ and parametrize
\begin{equation}
p_0=m\cosh\beta,\qquad p_1=m\sinh\beta\cos\theta,\qquad p_2=m\sinh\beta\sin\theta .
\end{equation}
Then, with $\delta=\varphi-\theta$,
\begin{equation}
C=m\,D,\qquad D:=\cosh\beta+\sinh\beta\cos\delta,\qquad \tP=\frac{\W}{C}=\frac{\fs}{D},
\end{equation}
and $\Theta_s=\fs\cosh\beta\,\dd\theta$. Next, let
\begin{equation}
\Gamma:=2\arctan\!\left(e^{-\beta}\tan\frac{\delta}{2}\right),\qquad
\partial_\delta\Gamma=\frac1D,\qquad \partial_\beta\Gamma=-\frac{\sin\delta}{D}.
\end{equation}
Since $\tP=\fs\,\partial_\delta\Gamma$ and $\dd\varphi=\dd\delta+\dd\theta$,
\begin{equation}
\tP\,\dd\varphi=\fs\,\dd\Gamma-\fs\,\partial_\beta\Gamma\,\dd\beta+\frac{\fs}{D}\,\dd\theta .
\end{equation}
We specify the tangential components of $\mathbf a$ by
\begin{equation}
\mathbf{a}\dd \mathbf{p}=a_\beta\,\dd\beta+a_\theta\,\dd\theta,\qquad
a_\beta=\fs\,\partial_\beta\Gamma=-\tP\sin\delta,\qquad
a_\theta=\fs\Big(\cosh\beta-\frac1D\Big).
\label{a-def}
\end{equation}
Then $\tP\,\dd\varphi=-\mathbf a\,\dd \mathbf p+\fs\cosh\beta\,\dd\theta+\fs\,\dd\Gamma$, and 
\begin{equation}
\mathbf p\,\dd \mathbf r'+\tP\,\dd\varphi=\mathbf p\,\dd \mathbf X+\fs\cosh\beta\,\dd\theta+\dd\big(\fs\,\Gamma-\mathbf p\,\mathbf a\big),
\end{equation}
which is \eqref{spin-primitive}. Finally, 
\begin{equation}
\epsilon^{\mu\nu\alpha}\,p_\mu\,\dd p_\nu\wedge\dd p_\alpha=2m^3\sinh\beta\;\dd\beta\wedge\dd\theta ,
\end{equation}
so $\dd\Theta_s=\fs\sinh\beta\,\dd\beta\wedge\dd\theta$ is \eqref{spin-term}.

Hence the pair $(\varphi,\tP)$ gives rise to the spin term of the Poincar\'e orbit with mass $m$ and spin $\fs$.
The shifted variable $\mathbf X=\mathbf r'+\mathbf a$ is the position variable of this orbit: it differs from
$\mathbf r'$ by a vector $\mathbf a$ orthogonal to $\mathbf p$ (Appendix~\ref{a-proof}), so that the symplectic form
becomes that of a spinning particle with momentum $\mathbf p$, position $\mathbf X$ and spin term $\dd\Theta_s$.
The remaining dynamics of $(y,\pi)$ is unaffected. The function $\Gamma$ is defined locally. Only
$\dd\Gamma$ enters the local identity. The one-form $\Theta_s$ is singular at $p_1=p_2=0$, and replacing $\cosh\beta$ by $\cosh\beta-1$
(which changes $\Theta_s$ by the closed form $\fs\,\dd\theta$) removes the singularity at $\beta=0$.

\section{Case 2: the square-root model}\label{sec:case2}
In this section we study the model $F=c_0+\sqrt{2c_1K}$ with ${\rm sgn}\,c_1={\rm sgn}\,K$.
For the positive square root we have
$\kappa:=\mathbf p_1\,\mathbf e_+=F'(K)=c_1/\sqrt{2c_1K}$.
We therefore work on the branch $c_1K>0$ with $c_1\kappa>0$.

In contrast to Case 1, here $\phi_1$ is quadratic in $\mathbf p_1$, the constraint $\phi_0$ contains no
$\mathbf p_1^2$ term, and $\mathbf p_1\,\mathbf e_+$ is not fixed by the constraints.
Hamilton's equations read
\begin{align}
\dot {\mathbf r}&=\tilde s\,\mathbf e_+,\qquad\dot{\mathbf e}_+=\tilde s\,\mathbf e_1,\qquad \dot{\mathbf e}_1=\tilde s\left(2\lambda_1\mathbf p_1+\lambda_{11}\mathbf e_1\right),
\qquad
\dot{\mathbf p}_1=-\tilde s\left[\mathbf p_++\lambda_{11}\mathbf p_1+2d_{+1}\mathbf e_++2d_{11}\mathbf e_1\right],\\
\dot{\mathbf p}_+&=-\tilde s\left[\mathbf p+2d_{++}\mathbf e_++2d_{+1}\mathbf e_1\right],\qquad\dot {\mathbf p}=0.
\end{align}
To fix the Lagrange multiplier $d_{++}$, we impose the gauge condition
\begin{equation}
\label{phi1+}
\phi_{1+}:=\mathbf p_1\mathbf p_+\approx0 .
\end{equation}
Preservation of the constraints and the gauge condition \eqref{phi1+} gives
\begin{equation}
\lambda_{1}=\frac1{2\kappa},\qquad
\lambda_{11}=0,\qquad
d_{11}=\frac B2-\frac{c_1}{2\kappa},\qquad
d_{+1}=0 ,\qquad d_{++}
=
\frac12\left[
\frac{c_1A^2}{\kappa^3}
+\frac{c_1B}{\kappa^2}
-\frac{c_1 q}{2\kappa^2}
-x
\right],
\end{equation}
where \begin{equation}
A:=\mathbf p_+\mathbf e_+,\qquad
B:=\mathbf p_+\mathbf e_1,
\label{AB}
\end{equation}
and $q$ and $x$ are  defined in \eqref{p-components}. 

We take as the second-class set
\begin{equation}
\chi_A=
(u_{++},u_{+1},u_{11},\phi_{11},\phi_1,\phi_{1+}).
\end{equation}
The constraint $\phi_0$ is first class.
On the constraint surface the Poisson-bracket matrix is
\begin{equation}
{\mathscr C}^{(2)}_{AB}
=
\begin{pmatrix}
0&0&0&0&0&2\kappa\\
0&0&0&0&2\kappa&A\\
0&0&0&-2&0&2B\\
0&0&2&0&2c_1&0\\
0&-2\kappa&0&-2c_1&0&0\\
-2\kappa&-A&-2B&0&0&0
\end{pmatrix},
\qquad
\det {\mathscr C}^{(2)}=64\,\kappa^4 .
\end{equation}
Hence it is nonsingular for $\kappa\neq0$.
The phase space has $18-6=12$ dimensions on the
second-class surface.

 {Solving the constraints, we find}
\begin{itemize}
\item $\phi_{11}=0$ removes the $\mathbf e_1$ component of $\mathbf p_1$, so
$\mathbf p_1=\kappa\mathbf e_-+\rho\mathbf e_+$ with $\rho=\mathbf p_1\,\mathbf e_-$;
\item $\phi_1=0$ gives $\mathbf p_1^2=2\kappa\rho=c_1$, i.e. $\rho=c_1/(2\kappa)$;
\item writing $\mathbf p_+=A\mathbf e_--B\mathbf e_1+\zeta\,\mathbf e_+$ with $\zeta=\mathbf p_+\mathbf e_-$,
the condition $\phi_{1+}=0$ reads $\kappa\zeta+\rho A=0$, i.e. $\zeta=-c_1A/(2\kappa^2)$.
\end{itemize}
Therefore
\begin{equation}
\mathbf p_1=\kappa\,\mathbf e_-+\frac{c_1}{2\kappa}\,\mathbf e_+,
\qquad
\mathbf p_+=A\,\mathbf e_--B\,\mathbf e_1-\frac{c_1A}{2\kappa^2}\,\mathbf e_+ ,
\end{equation}
and \eqref{K2} reads
\be
 K =\frac{c_1}{2\kappa^2}.
\ee
The remaining constraint, which is first class and therefore not part of the second-class set, is
\begin{equation}
\phi_0=q+B-c_0\approx0 .
\end{equation}

After fixing the multipliers, the Hamiltonian takes the form
\begin{equation}
H=\tilde s\left[\phi_0+\lambda_1\phi_1+d_{11}u_{11}+d_{++}u_{++}\right].
\end{equation}
In the pseudo-arc length parametrization the equations of motion become
\be
\frac{d\mathbf r}{ds}=\mathbf e_+,\qquad
\frac{d\mathbf e_+}{ds}=\mathbf e_1,\qquad
\frac{d\mathbf e_1}{ds}=\frac{\mathbf p_1}{\kappa},\qquad
\frac{d\mathbf p_1}{ds}=-\mathbf p_+-2d_{11}\mathbf e_1,\qquad \frac{d\mathbf p_+}{ds}=-\mathbf p-2d_{++}\mathbf e_+,\qquad \frac{d\mathbf p}{ds}=0.\ee
Comparison with the Frenet equations identifies
\begin{equation}
\mathbf e_-=\frac{1}{\kappa}
\left(\mathbf p_1-\frac{c_1}{2\kappa}\mathbf e_+\right),
\qquad K=\frac{c_1}{2\kappa^2}.
\end{equation}
Following the notation of the direct dynamical description, introduce
\begin{equation}
q_1=q=\mathbf p\,\mathbf e_+,\qquad
\pi_1=\pi=\mathbf p\,\mathbf e_1,\qquad
q_2=-\kappa,\qquad \pi_2=A,\qquad x=\mathbf p\,\mathbf e_-.
\end{equation}
On the full constraint surface $B=c_0-q_1$, and hence
\be 
\mathbf p_1=-q_2\mathbf e_--\frac{c_1}{2q_2}\mathbf e_+,\qquad
\mathbf p_+=(q_1-c_0)\mathbf e_1+\pi_2\mathbf e_-
-\frac{c_1\pi_2}{2q_2^2}\mathbf e_+,\qquad
\mathbf p=q_1\mathbf e_--\pi_1\mathbf e_1+x\mathbf e_+.
\ee
The Lorentz generator and the two Poincar\'e Casimirs are
\be 
\mathbf J=\mathbf p\times\mathbf r+
\left(c_0-q_1-\frac{c_1}{2q_2}\right)\mathbf e_+
+q_2\mathbf e_--\pi_2\mathbf e_1,\qquad
\mathbf p^2=2q_1x-\pi_1^2,\qquad
\mathbf p\,\mathbf J=
\left(c_0-q_1-\frac{c_1}{2q_2}\right)q_1+q_2x-\pi_1\pi_2.
\ee
For $q_1\ne0$, elimination of $x$ gives
\begin{equation}
2\mathbf p\,\mathbf J=
2q_1(c_0-q_1)-c_1\frac{q_1}{q_2}
+\frac{q_2}{q_1}(\mathbf p^2+\pi_1^2)-2\pi_1\pi_2.
\end{equation}
The equations of motion imply 
\be 
\frac{dq_1}{ds}=\pi_1,\qquad
\frac{dq_2}{ds}=\pi_2,\qquad
\frac{d\pi_1}{ds}=x+\frac{c_1q_1}{2q_2^2},\qquad
\frac{d\pi_2}{ds}=c_0-2q_1,\qquad 
\frac{dx}{ds}=\frac{c_1\pi_1}{2q_2^2}.
\ee
In particular, for $q_1\ne0$,
\begin{equation}
\frac{d\pi_1}{ds}=
\frac{\mathbf p^2+\pi_1^2}{2q_1}+\frac{c_1q_1}{2q_2^2}.
\end{equation}
Both Casimirs are conserved by these equations.

Restricting the symplectic potential \eqref{sympot} to the second-class surface gives 
\begin{equation}
\Theta_{\rm red}
=
\mathbf p\,\dd\mathbf r
+A\,\mathbf e_-\,\dd\mathbf e_+
-B\,\mathbf e_1\,\dd\mathbf e_+
+\kappa\,\mathbf e_-\,\dd\mathbf e_1
+\frac{c_1}{2\kappa}\,\mathbf e_+\,\dd\mathbf e_1 .
\end{equation}
Using \eqref{minus-d-1} we obtain
\begin{equation}
\Theta_{\rm red}
=
\mathbf p\,\dd\mathbf r
+\kappa\,\dd\ell
+(A+\kappa\ell)\,\dd\sigma
+\frac{1}{\sqrt2}\left[
e^\sigma\!\left(B-A\ell-\frac{\kappa\ell^2}{2}+\frac{c_1}{2\kappa}\right)
-\kappa e^{-\sigma}
\right]\dd\varphi .
\end{equation}
We therefore define the canonical momenta
\begin{equation}
P_\ell=\kappa,\qquad
P_\sigma=A+\kappa\ell,\qquad P_\varphi
=
\frac{1}{\sqrt2}\left[
e^\sigma\!\left(B-A\ell-\frac{\kappa\ell^2}{2}+\frac{c_1}{2\kappa}\right)
-\kappa e^{-\sigma}
\right].
\end{equation}
Then
\begin{equation}
\Theta_{\rm red}
=
\mathbf p\,\dd\mathbf r
+
P_\sigma\dd\sigma
+
P_\varphi\dd\varphi
+
P_\ell\dd\ell,
\qquad 
\omega_{\rm red}
=
\dd \mathbf p\wedge \dd\mathbf r
+
\dd P_\sigma\wedge\dd\sigma
+
\dd P_\varphi\wedge\dd\varphi
+
\dd P_\ell\wedge\dd\ell ,
\end{equation}
and the reduced Hamiltonian is
\begin{equation}
H_{\rm red}
=
\tilde s
\left[
\sqrt2\,e^{-\sigma}P_\varphi
+P_\ell\,e^{-2\sigma}
+\ell P_\sigma
-\frac12P_\ell\,\ell^2
-\frac{c_1}{2P_\ell}
+q-c_0
\right],
\label{H-reduced-case-2}
\end{equation}
where, following \eqref{e-=},
\be 
q=\frac{e^\sigma}{\sqrt2}(p_0+p_1\cos\varphi+p_2\sin\varphi).
\ee
The reduced space has dimension $12$ and $H_{\rm red}\approx0$ is first class; quotienting by its
flow leaves $10$ dimensions.

 {We return to this result in Case~3, whose reduced Hamiltonian also encompasses that of Case~2 (see \eqref{Case2-in-case3}).}
Example~2 at the end of Section~\ref{sec:case3} treats the square-root model explicitly.

\section{Case 3: regular generic models}\label{sec:case3}

In this section we treat Case~3, $F\neq F_1,F_2$. As in Case~2, we use the gauge-fixing condition \eqref{phi1+}. The variable $K$ is given by $K=R(\kappa)$ with $\kappa=\mathbf p_1\,\mathbf e_+ \neq 0$ (cf. \eqref{kp}).

The derivatives of the constraints are
\[
\frac{\partial\phi_1}{\partial\mathbf p_1}=2\mathbf p_1-\Phi'\,\mathbf e_+,\qquad
\frac{\partial\phi_1}{\partial\mathbf e_+}=-\Phi'\,\mathbf p_1 ,\qquad
\frac{\partial\phi_0}{\partial\mathbf p_1}=2h'\,\mathbf p_1 ,\qquad {\rm where}\qquad \Phi(\kappa):=2\kappa^2R(\kappa)
\]
and $h$ is given by \eqref{h-def}.  

Here $h'\equiv \dd h/\dd(\mathbf p_1^2)$. On $\phi_1=0$ one has $\mathbf p_1^2=2\kappa^2R(\kappa)$
and $h=2\kappa R(\kappa)-F(R(\kappa))$, so $\dd h/\dd\kappa=2R+\kappa R'$ and
$\dd(\mathbf p_1^2)/\dd\kappa=2\kappa(2R+\kappa R')$, which gives $h'=1/(2\kappa)$.

The equations of motion read
\begin{align}
\dot{\mathbf r}&=\tilde s\,\mathbf e_+ ,\qquad
\dot{\mathbf e}_+=\tilde s\,\mathbf e_1,\qquad
\dot{\mathbf e}_1=\tilde s\left[2h'\mathbf p_1+\lambda_1\left(2\mathbf p_1-\Phi'\mathbf e_+\right)+\lambda_{11}\mathbf e_1\right],\\
\dot{\mathbf p}_+&=-\tilde s\left[\mathbf p-\lambda_1\Phi'\,\mathbf p_1+2d_{++}\mathbf e_++2d_{+1}\mathbf e_1\right],\qquad
\dot{\mathbf p}_1=-\tilde s\left[\mathbf p_++\lambda_{11}\mathbf p_1+2d_{+1}\mathbf e_++2d_{11}\mathbf e_1\right],\qquad \dot{\mathbf p}=0.
\end{align}

Using $h'\approx1/(2\kappa)$, we require the constraints and the gauge
condition \eqref{phi1+} to be preserved. This fixes the Lagrange multipliers,
\begin{equation}
\lambda_{1}= \lambda_{11}=0,\quad
d_{11}=\frac B2-\kappa R(\kappa),\quad
d_{+1}=\frac{\Phi'(\kappa)}{4\kappa}\,A=\frac{A}{2}\left(2R+\kappa R'\right),\quad 
d_{++}
=
\frac12\left[
2R\,B-R'A^2-R\,q-x
\right],
\end{equation}
where $R=R(\kappa)$, $R'=R'(\kappa)$,  $A$ and $B$ are defined in \eqref{AB}, while  $q$ and $x$ are defined in \eqref{p-components}.
%
%
%
%
We take as the second-class set
\begin{equation}
\chi_A=
(u_{++},u_{+1},u_{11},\phi_{11},\phi_1,\phi_{1+}).
\end{equation}
The constraint $\phi_0$ is first class.  On the constraint surface the Poisson-bracket matrix is
\begin{equation}
{\mathscr C}^{(3)}_{AB}
=
\begin{pmatrix}
0&0&0&0&0&2\kappa\\
0&0&0&0&2\kappa&A\\
0&0&0&-2&0&2B\\
0&0&2&0&\mathsf z_1&0\\
0&-2\kappa&0&-\mathsf z_1&0&\mathsf z_2\\
-2\kappa&-A&-2B&0&-\mathsf z_2&0
\end{pmatrix},\qquad \det {\mathscr C}^{(3)}=64\,\kappa^4 ,
\end{equation}
with
\begin{equation}
\mathsf z_1:=\{\phi_{11},\phi_1\}=2\mathbf p_1^2-\kappa\Phi'=-2\kappa^3R'(\kappa),
\qquad
\mathsf z_2:=\{\phi_1,\phi_{1+}\}=-\Phi'\,\mathbf p_1^2 .
\end{equation}
Its determinant is
independent of $\mathsf z_1$ and $\mathsf z_2$, so ${\mathscr C}^{(3)}$ is nonsingular for $\kappa\neq0$.   The phase space
has $18-6=12$ dimensions on the second-class surface.

  {As in Case~2, solving the constraints yields}
\begin{itemize}
\item $\phi_{11}=0$ removes the $\mathbf e_1$ component of $\mathbf p_1$, so
$\mathbf p_1=\kappa\mathbf e_-+\rho\mathbf e_+$ with $\rho=\mathbf p_1\,\mathbf e_-$;
\item $\phi_1=0$ gives $\mathbf p_1^2=2\kappa\rho=2\kappa^2R(\kappa)$, i.e. $\rho=\kappa R(\kappa)$;
\item writing $\mathbf p_+=A\mathbf e_--B\mathbf e_1+\zeta\,\mathbf e_+$, the condition $\phi_{1+}=0$ reads $\kappa\zeta+\rho A=0$, i.e. $\zeta=-R(\kappa)A$.
\end{itemize}
Therefore
\begin{equation}
\mathbf p_1=\kappa\left[\mathbf e_-+R(\kappa)\,\mathbf e_+\right],
\qquad
\mathbf p_+=A\left[\mathbf e_--R(\kappa)\,\mathbf e_+\right]-B\,\mathbf e_1 ,
\end{equation}
which in particular gives 
    \begin{equation}
    \W=-A\pi+Bq+\kappa(Rq-x).
    \label{W-case3}
    \end{equation}
The remaining first-class constraint is
\begin{equation}
\phi_0=q+B+2\kappa R(\kappa)-F\!\left(R(\kappa)\right)\approx0 .
\label{phi0-B}
\end{equation}

On the second-class surface, the symplectic potential \eqref{sympot} becomes 
\begin{equation}
\Theta_{\rm red}
=
\mathbf p\,\dd\mathbf r
+A\,\mathbf e_-\,\dd\mathbf e_+
-B\,\mathbf e_1\,\dd\mathbf e_+
+\kappa\,\mathbf e_-\,\dd\mathbf e_1
+\kappa R(\kappa)\,\mathbf e_+\,\dd\mathbf e_1 .
\end{equation}
Using \eqref{minus-d-1} we obtain
\begin{equation}
\Theta_{\rm red}
=
\mathbf p\,\dd\mathbf r
+\kappa\,\dd\ell
+(A+\kappa\ell)\,\dd\sigma
+\frac{1}{\sqrt2}\left[
e^\sigma\!\left(B-A\ell-\frac{\kappa\ell^2}{2}+\kappa R(\kappa)\right)
-\kappa e^{-\sigma}
\right]\dd\varphi .
\end{equation}
Define the canonical momenta
\begin{equation}
P_\ell=\kappa,\qquad
P_\sigma=A+\kappa\ell,\qquad P_\varphi
=
\frac{1}{\sqrt2}\left[
e^\sigma\!\left(B-A\ell-\frac{\kappa\ell^2}{2}+\kappa R(\kappa)\right)
-\kappa e^{-\sigma}
\right].
\end{equation}
Then
\begin{equation}
\Theta_{\rm red}
=
\mathbf p\,\dd\mathbf r
+
P_\sigma\dd\sigma
+
P_\varphi\dd\varphi
+
P_\ell\dd\ell,
\qquad 
\omega_{\rm red}=d\Theta_{\rm red}
=
\dd p_\mu\wedge\dd r^\mu
+
\dd P_\sigma\wedge\dd\sigma
+
\dd P_\varphi\wedge\dd\varphi
+
\dd P_\ell\wedge\dd\ell .
\end{equation}
Inverting the definitions with $\kappa=P_\ell$,
\begin{equation}
A=P_\sigma-P_\ell\,\ell,\qquad
B
=
\sqrt2\,e^{-\sigma}P_\varphi
+P_\ell\,e^{-2\sigma}
+\ell P_\sigma
-\frac12P_\ell\,\ell^2
-P_\ell R(P_\ell).
\label{B-case3}\end{equation}
Inserting $B$ in $\phi_0=q+B+2\kappa R-F(R)$ and using $F^*(\kappa)=\kappa R-F(R)$, we verify that the reduced Hamiltonian is
\begin{equation}
H_{\rm red}
=
\tilde s
\left[
\sqrt2\,e^{-\sigma}P_\varphi
+P_\ell\,e^{-2\sigma}
+\ell P_\sigma
-\frac12P_\ell\,\ell^2
+F^*(P_\ell)
+q
\right],
\qquad F^{*\prime}(P_\ell)=R(P_\ell).
\end{equation}
The reduced space has dimension $12$ and $H_{\rm red}\approx0$ is first class; quotienting by its flow leaves $10$
dimensions.  Finally, we note that Case~2, \eqref{H-reduced-case-2}, corresponds to
\be
F^*=-\frac{c_1}{2P_\ell}-c_0.
\label{Case2-in-case3}
\ee
Using \eqref{W-case3} together with \eqref{B-case3},
\[
q=\frac{e^{\sigma}}{\sqrt2}\,C,\qquad
\pi=C'+\ell q,\qquad
x=\frac{e^{-\sigma}}{\sqrt2}\,(C+2C'')+\ell C'+\frac{\ell^2}{2}\,q ,
\]
with $C$ given in \eqref{C-of-varphi}, one verifies that 
    \be
    \W=C(\varphi)\,\tP ,\qquad {\rm where} \quad \tP:=P_\varphi-\frac{C'}{C}P_\sigma-\frac{C''}{q}P_\ell .
    \ee
The spin contribution in the positive-energy massive sector is therefore
the same as in \eqref{spin-primitive}--\eqref{spin-term}, with the shift
of $\mathbf r$ specified below.

On the patch $q>0$ we introduce
\begin{equation}
u=\sqrt q,\qquad v=\frac{P_\ell}{u},\qquad 
p_v=-\frac{\pi}{u},\qquad
p_u=\frac{2P_\sigma-\ell P_\ell}{u}+\frac{C'P_\ell}{u^{3}} .
\end{equation}
To allow variations of $\mathbf p$, we use
$\dd\sigma=2\dd u/u-\dd C/C$ and $\dd\ell=\dd[(\pi-C')/u^2]$,
where $\dd C=C'\dd\varphi+\sqrt2\,\mathbf n_+\,\dd\mathbf p$
and $\dd C'=C''\dd\varphi+\mathbf u\,\dd\mathbf p$. We obtain
\begin{equation}
\Theta_{\rm red}=\mathbf p\,\dd{\mathbf r}'+p_u\dd u+p_v\dd v+\tP\,\dd\varphi-\dd A,\qquad{\rm where}\quad   {\mathbf r}':=\mathbf r+\frac{\sqrt2\,P_\sigma}{C}\,\mathbf n_+ +\frac{P_\ell}{q}\,\mathbf u . 
\end{equation}
Indeed, the shift contributes
$\mathbf p\,(\mathbf r'-\mathbf r)=P_\sigma+P_\ell C'/q$,
so the exact term is
$\dd[P_\ell\pi/q-P_\sigma-P_\ell C'/q]=-\dd A$.
Moreover $A=P_\sigma-P_\ell\ell=\tfrac12\,(u\,p_u+v\,p_v)$, $q=u^2$, $\pi=-u\,p_v$, $P_\ell=uv$.
Using \eqref{W-case3} to eliminate $B$ and setting $x=(m^2+\pi^2)/(2q)$, we obtain
\begin{equation}
\phi_0=q+\frac{\W}{q}+\frac{A\pi}{q}+\frac{P_\ell(\pi^2+m^2)}{2q^2}+F^*(P_\ell)
=-\tfrac12\,p_up_v+\frac{m^2v}{2u^{3}}+\frac{\W}{u^{2}}+u^{2}+F^*(uv).
\end{equation}
This gives 
\be 
\omega_4=\dd p_u\wedge\dd u+\dd p_v\wedge\dd v ,
\ee
after fixing $\mathbf p$ and taking the quotient of a level set of $\W$ by its Hamiltonian flow. The remaining dynamics is governed by the constraint
\begin{equation}
H_U=p_up_v-U\approx 0,\qquad U(u,v)=\frac{m^2v}{u^{3}}+\frac{2\W}{u^{2}}+2u^{2}+2F^*(uv)
\end{equation}
Since $H_U=-2\phi_0$, the pseudo-arc flow is $\dfrac{\dd}{\dd s}=\{\,\cdot\,,\phi_0\}=-\tfrac12\{\,\cdot\,,H_U\}$.
For instance $\dd u/\dd s=-\tfrac12p_v$ and $\dd v/\dd s=-\tfrac12p_u$, which gives $\dd q/\dd s=\pi$.

\subsection{Quadratic first integrals}

Consider a function quadratic in the momenta,
\begin{equation}
\mathcal J=f(u,v)\,p_u^2+g(u,v)\,p_up_v+h(u,v)\,p_v^2 .
\end{equation}
We call $\mathcal J$ a first integral if $\{\mathcal J,H_U\}=0$ on $\{H_U=0\}$.
Substituting $p_v=U/p_u$ (with $U\neq0$) into $\{\mathcal J,H_U\}/U$ gives
\begin{equation}
\frac{f_v}{U}\,p_u^3
+\Bigl(f_u+g_v+\frac{2fU_u+gU_v}{U}\Bigr)p_u
+\frac{g_uU+gU_u+h_vU+2hU_v}{p_u}
+\frac{h_uU^2}{p_u^3}.
\end{equation}
The four powers of $p_u$ are linearly independent, so $\mathcal J$ is conserved
iff $f=f(u)$, $h=h(v)$ and
\begin{equation}
\partial_v(gU)=-(f'U+2fU_u),\qquad
\partial_u(gU)=-(h'U+2hU_v).
\label{eq:g_system}
\end{equation}
The compatibility condition $\partial_u\partial_v(gU)=\partial_v\partial_u(gU)$ is
\begin{equation}
2fU_{uu}+3f'U_u+f''U=2hU_{vv}+3h'U_v+h''U .
\label{eq:BD}
\end{equation}
Given a solution $(f,h)\neq(0,0)$, $gU$ is fixed by \eqref{eq:g_system} up to an
additive constant (which changes the integral by a constant on the constraint surface), and $\mathcal J$ is
functionally independent of $H_U$ at generic points because on the constraint surface
\begin{equation}
\mathcal J=f\,p_u^2+gU+h\,\frac{U^2}{p_u^2}
\end{equation}
is nonconstant in $p_u$.

\subsection{Jacobi metric and Killing tensors}
On any connected patch with $U\ne0$, introduce the Lorentzian metric
\begin{equation}
 d\ell_J^2=2U(u,v)\,du\,dv,\qquad G=\tfrac12 g_J^{ij}p_i p_j=\frac{p_up_v}{U}.
\end{equation}
Since $H_U=U(G-1)$, the two Hamiltonian vector fields satisfy $X_{H_U}=U X_G$ on the constraint surface. Thus the internal trajectories, projected onto configuration space and with a change of parameter, are geodesics of this metric on $G=1$. This construction is local and does not extend directly through zeros of $U$.

For a homogeneous quadratic function $\mathcal J$, weak conservation on $H_U=0$ implies strong conservation under $G$: the cubic polynomial $\{\mathcal J,G\}$ vanishes on $G=1$, hence by homogeneity on the open cone $G>0$ and therefore identically in the momenta. Writing $\mathcal J=T^{ij}p_i p_j$, this is precisely the Killing tensor equation $\nabla^{(i}T^{jk)}=0$ for $g_J$. Conversely, each such tensor yields a weak integral of $H_U$. Equations \eqref{eq:g_system} and \eqref{eq:BD} therefore give the Killing tensor equations and their compatibility condition in null coordinates. The additive freedom in $gU$ corresponds to adding a constant multiple of $G$, i.e. the inverse metric tensor up to normalization. This gives a geometric route to the search for further integrable choices of $F$.

\subsection{Example 1: quadratic \texorpdfstring{$F^*$}{F*}}

Let $F^*(\kappa)=c_2\kappa^2+c_1\kappa+c_0$ with $c_2>0$. Then
\begin{equation}
U=\frac{m^2v}{u^3}+\frac{2\mathcal W}{u^2}+2u^2+2c_2u^2v^2+2c_1uv+2c_0 ,
\end{equation}
and $F(K)=\dfrac{(K-c_1)^2}{4c_2}-c_0$ for $K=F^{*\prime}(\kappa)=2c_2\kappa+c_1$.
Consider the function
\begin{equation}
\mathcal J=c_2(up_u-vp_v)^2+4p_v^2+G(u,v),\qquad {\rm where }\quad G=\frac{4c_2m^2v^2}{u^2}+\frac{4m^2}{u^2}+\frac{8c_2\mathcal W v}{u}-8c_2u^3v-8c_1u^2 .
\end{equation}
We show below that $\mathcal J$ is a first integral on $\{H_U=0\}$.

Define $X,Y$ by
\begin{equation}
X=\ln u+\operatorname{arsinh}\frac{\sqrt{c_2}\,v}{2},\qquad
Y=\ln u-\operatorname{arsinh}\frac{\sqrt{c_2}\,v}{2},
\end{equation}
equivalently $u^2=e^{X+Y}$ and $v=\dfrac{2}{\sqrt{c_2}}\sinh\dfrac{X-Y}{2}$, so that
\begin{equation}
\sqrt{c_2}\,uv=e^X-e^Y,\qquad e^X+e^Y=u\sqrt{c_2v^2+4}.
\end{equation}
Since $\partial_vX=-\partial_vY=\sqrt{c_2}\,u/(e^X+e^Y)$,
\begin{equation}
up_u=p_X+p_Y,\qquad
p_v=\frac{\sqrt{c_2}\,u}{e^X+e^Y}(p_X-p_Y),\qquad
p_up_v=\frac{\sqrt{c_2}}{e^X+e^Y}(p_X^2-p_Y^2),
\end{equation}
and, using $up_u-vp_v=\dfrac{2(e^Yp_X+e^Xp_Y)}{e^X+e^Y}$,
\begin{equation}
c_2(up_u-vp_v)^2+4p_v^2=\frac{4c_2\,(e^Yp_X^2+e^Xp_Y^2)}{e^X+e^Y}.
\label{eq:quad_XY}
\end{equation}
A direct computation gives
\begin{equation}
\frac{e^X+e^Y}{\sqrt{c_2}}\,U=\mathcal A(X)+\mathcal B(Y),
\qquad
\mathcal A(X)=\frac{2}{\sqrt{c_2}}\bigl(e^{3X}+c_0e^{X}+\mathcal W e^{-X}\bigr)
+\frac{2c_1}{c_2}e^{2X}-\frac{m^2}{c_2}e^{-2X},
\end{equation}
and $\mathcal B(Y)$ is $-\mathcal A$ with $e^X$ replaced by $-e^Y$. Hence
\begin{equation}
H_U=\frac{\sqrt{c_2}}{e^X+e^Y}\,\mathcal C,\qquad
\mathcal C=p_X^2-p_Y^2-\mathcal A(X)-\mathcal B(Y),
\end{equation}
and on $\{\mathcal C=0\}$ the constraint separates:
\begin{equation}
p_X^2-\mathcal A(X)=p_Y^2+\mathcal B(Y)=E .
\label{eq:sep}
\end{equation}
On $\{\mathcal C=0\}$ the Hamiltonian vector fields of $H_U$ and $\mathcal C$ are
proportional, $\{\,\cdot\,,H_U\}=\dfrac{\sqrt{c_2}}{e^X+e^Y}\{\,\cdot\,,\mathcal C\}$,
so they give the same unparametrized trajectories.

\begin{proposition}
On the constraint surface, $\mathcal J=4c_2E$. In particular, $\mathcal J$ is a
first integral.
\end{proposition}
\begin{proof}
By \eqref{eq:quad_XY} and \eqref{eq:sep},
\begin{equation}
c_2(up_u-vp_v)^2+4p_v^2=4c_2E+\frac{4c_2\,(e^Y\mathcal A-e^X\mathcal B)}{e^X+e^Y}.
\end{equation}
Using $e^{X+Y}=u^2$, $e^X-e^Y=\sqrt{c_2}\,uv$ and
$e^{2X}-e^{X+Y}+e^{2Y}=u^2(1+c_2v^2)$, one finds (the $c_0$ terms cancel)
\begin{equation}
\frac{e^Y\mathcal A-e^X\mathcal B}{e^X+e^Y}
=2uv\Bigl(u^2-\frac{\mathcal W}{u^2}\Bigr)+\frac{2c_1}{c_2}u^2
-\frac{m^2}{c_2}\,\frac{1+c_2v^2}{u^2},
\end{equation}
so $-4c_2(e^Y\mathcal A-e^X\mathcal B)/(e^X+e^Y)=G(u,v)$ and $\mathcal J=4c_2E$.
Since $E=p_X^2-\mathcal A(X)$ is conserved by the $\mathcal C$-flow, so is $\mathcal J$.
\end{proof}

Let $t$ denote the parameter of the $\mathcal C$-flow. Then $\dfrac{\dd X}{\dd t}=2p_X$ and
$\dfrac{\dd Y}{\dd t}=-2p_Y$, so by \eqref{eq:sep}
\begin{equation}
\Big(\frac{\dd X}{\dd t}\Big)^{2}=4\bigl(E+\mathcal A(X)\bigr),\qquad
\Big(\frac{\dd Y}{\dd t}\Big)^{2}=4\bigl(E-\mathcal B(Y)\bigr),\qquad E=\frac{\mathcal J}{4c_2}.
\end{equation}
 {The parameter $t$ is distinct from the pseudo-arc length:} since $H_U=-2\phi_0$, one has
$\dd/\dd s=-\tfrac12\{\,\cdot\,,H_U\}$, and
\begin{equation}
\dd s=-\frac{2\,(e^{X}+e^{Y})}{\sqrt{c_2}}\,\dd t .
\end{equation}
The orbits satisfy
\begin{equation}
\int\frac{\mathrm dX}{\sqrt{E+\mathcal A(X)}}=\pm\int\frac{\mathrm dY}{\sqrt{E-\mathcal B(Y)}}+\mathrm{const},
\end{equation}
on intervals where both radicands are nonnegative (continued across turning
points), and the torsion is $K=2\sqrt{c_2}\,(e^X-e^Y)+c_1$.

\begin{remark}
With $z=e^X$, one has $E+\mathcal A=\mathcal P(z)/z^2$, where
\begin{equation}
\mathcal P(z)=\frac{2}{\sqrt{c_2}}z^5+\frac{2c_1}{c_2}z^4+\frac{2c_0}{\sqrt{c_2}}z^3
+Ez^2+\frac{2\mathcal W}{\sqrt{c_2}}z-\frac{m^2}{c_2},
\end{equation}
and $\mathrm dX/\sqrt{E+\mathcal A}=\mathrm dz/\sqrt{\mathcal P(z)}$. For $z=e^Y$, the sign in $\mathcal B$ gives
$E-\mathcal B(Y)=\mathcal P(-z)/z^2$, so
$\mathrm dY/\sqrt{E-\mathcal B(Y)}=\mathrm dz/\sqrt{\mathcal P(-z)}$. For distinct roots, the curve
$w^2=\mathcal P(z)$ has genus two, so the quadratures are hyperelliptic (this
also holds for $m=0$, $\mathcal W\ne0$). If $m=\mathcal W=0$, then $\mathcal P$
has the factor $z^2$ and the reduced curve is generically elliptic; if also
$c_0=c_1=0$, the quadratures are elementary. The case $c_2<0$ needs a different
parametrization and is not covered.
\end{remark}

\subsection{Example 2: the square-root model}

Consider the Case~2 model
\[
F(K)=c_0+\sqrt{2c_1K},\qquad c_1>0,
\]
on the branch $\kappa>0$, so that $v=\kappa/u>0$ (recall $u=\sqrt q>0$). Its Legendre
transform is
\[
F^*(\kappa)=-\frac{c_1}{2\kappa}-c_0 ,
\]
and the reduced Hamiltonian $H_U=p_up_v-U$ has
\begin{equation}
U=\frac{m^2v}{u^3}+\frac{2\W}{u^2}+2u^2-\frac{c_1}{uv}-2c_0 .
\end{equation}
The torsion is $K=F^{*\prime}(\kappa)=c_1/(2u^2v^2)$.

For the exceptional parameter choice
\begin{equation}
m=\W=c_0=0,\qquad U=2u^2-\frac{c_1}{uv},
\end{equation}
the system admits the quadratic first integral
\begin{equation}
\mathcal J
=u^2p_u^2+9v^2p_v^2-\frac{12u^3v}{U}\,p_up_v
\;\approx\;
u^2p_u^2+9v^2p_v^2-12u^3v ,
\end{equation}
where the second form uses $p_up_v=U$ on $\{H_U=0\}$.
The homogeneous expression requires $U\ne0$. The second expression
extends smoothly through $U=0$ for $u,v>0$.
It corresponds to $f=u^2$, $h=9v^2$ and $gU=-12u^3v$ in
\eqref{eq:g_system}, which is satisfied since
\begin{equation}
f'U+2fU_u=12u^3,\qquad h'U+2hU_v=36\,u^2v ,
\end{equation}
and the compatibility condition \eqref{eq:BD} holds, with both sides equal to $36u^2$.

\section{Discussion and conclusions}

 {We have developed a Hamiltonian formulation} of relativistic particles in
three-dimensional Minkowski space  {whose worldlines are null curves} and whose
action $S=\int F(K)\,ds$ has a density $F$ that depends only on the torsion $K$. The
constraint structure depends on $F$, and we distinguished four cases: $F$
constant, $F$ linear in $K$, $F=c_0+\sqrt{2c_1K}$, and the regular generic case.
For the last three we solved the second-class constraints and derived the
reduced symplectic potential. In the square-root and generic cases, the
second-class surface has dimension $12$, and the quotient by the first-class
constraint leaves a reduced phase space of dimension $10$.

A feature common to all three cases is that the mass $m$ and the Pauli--Luba\'nski
scalar $\W=\mathbf p\,\mathbf J$ are conserved, and that, in the positive-energy massive sector, a canonical pair
$(\varphi,\tP)$ on the reduced phase space gives rise to the spin term of a Poincar\'e orbit with
mass $m$ and spin $\fs=\W/m$. At fixed Poincar\'e invariants, this spin contribution is independent of the choice of $F$. The choice of $F$ determines the internal Hamiltonian and may restrict the admissible values of the invariants. For
nonlinear $F$, this dynamics is a constrained system with two degrees of freedom,
$H_U=p_up_v-U(u,v)\approx0$, in which $F$ enters only through its Legendre
transform $F^*$.  {This common Hamiltonian description provides a framework for classifying first integrals.}
 {We derived conditions for a first integral quadratic in the momenta and showed}
that for quadratic $F^*$, i.e.\ $F(K)=\frac{(K-c_1)^2}{4c_2}-c_0$ with $c_2>0$, the
constraint separates and the model is integrable, with hyperelliptic
quadratures. The canonical separation in $X,Y$ identifies the quadratic
integral with $4c_2$ times the separation constant  {and provides a Hamiltonian
derivation of the quadratures studied in Ref.~\cite{Gim10}. The new element here is the explicit canonical separation obtained through Hamiltonian reduction.}
The square-root model, whose constraints differ from the generic ones, has
a quadratic first integral for the special choice $m=\W=c_0=0$ ($\mathbf p^2=0$).
For $F$ linear in $K$, the reduced dynamics is one-dimensional and is solved
by elliptic functions. In the range of parameters we analysed, negative energy
appears only for $c_1>0$ and only on solutions that are  {incomplete with respect to pseudo-arc length.}

Several questions remain open. The analysis of the sign of the energy was
limited to the linear model and to a restricted range of its parameters, and we
did not consider interactions. Quadratic first integrals of the generic
system are characterized locally by the conditions \eqref{eq:g_system} and \eqref{eq:BD},
 {and we have exhibited explicit solutions for the two examples above.} It would be of interest to
find other functions $F$ for which these conditions can be solved, and to treat
the case $c_2<0$, which requires a different parametrization. Finally,
 {the classical Hamiltonian formulation obtained here provides a starting point for}
quantization. We expect it to be relevant for the description of particles with
arbitrary spin in $2+1$ dimensions.

\section*{AI-assisted language editing}

During the preparation of this manuscript, ChatGPT (OpenAI) was used to assist with language editing and improving the clarity and readability of the text. The authors have reviewed the resulting text and take full responsibility for the content, accuracy, and originality of the manuscript.

\appendix

\section{Curvatures in an arbitrary parametrization}
\label{app:arbitrary-parametrization}

Here we collect expressions for the curvatures of non-null and null curves
in terms of ordinary derivatives with respect to an arbitrary
orientation-preserving parameter $\tau$. We denote
\begin{equation}
\mathbf r^{(i)}=\frac{d^i\mathbf r}{d\tau^i},\qquad
(g_I)_{ij}=\mathbf r^{(i)}\,\mathbf r^{(j)},\qquad
\Delta_I(\tau)=\det g_I,\qquad \Delta_0(\tau)=1 ,
\label{app:gram}
\end{equation}
in which $i,j=1,\cdots,I$. Under a change from a parameter $s$ to $\tau$ with $v=ds/d\tau>0$,
the derivatives are related by a triangular transformation whose
diagonal entries are $v^i$. Consequently, the Gram determinants
satisfy $\Delta_I(\tau)=v^{I(I+1)}\Delta_I(s)$.

For a non-null curve, setting $v=\sqrt{|\dot{\mathbf r}^{\,2}|}$,
the magnitudes of the extrinsic curvatures are
\begin{equation}
K_I=\frac{1}{\sqrt{|\dot{\mathbf r}^{\,2}|}}
\frac{\sqrt{|\Delta_{I-1}(\tau)\Delta_{I+1}(\tau)|}}{|\Delta_I(\tau)|},
\qquad I=1,\ldots,D-1 ,
\label{app:nonnull-curvatures}
\end{equation}
provided the corresponding osculating subspaces are non-degenerate.
For a null curve with spacelike acceleration we use
\begin{equation}
ds=\tilde{s}\,d\tau,\qquad
\tilde{s}=(-\ddot{\mathbf r}^{\,2})^{1/4},\qquad
\frac{d}{ds}=\frac{1}{\tilde{s}}\frac{d}{d\tau}.
\label{app:null-pseudoarc}
\end{equation}
The higher null curvatures, wherever the corresponding osculating
subspaces are non-degenerate, can be written as
\begin{equation}
K_I=\frac{1}{\tilde{s}}
\frac{\sqrt{|\Delta_I(\tau)\Delta_{I+2}(\tau)|}}{|\Delta_{I+1}(\tau)|},
\qquad I=3,\ldots,D-2 .
\label{app:higher-null-curvatures}
\end{equation}
The second curvature must be considered separately: the nullity of
$\dot{\mathbf r}$ implies $\Delta_1(\tau)=\Delta_2(\tau)=0$, whereas
$\Delta_3(\tau)=\tilde{s}^{12}$. In the pseudo-arc parametrization,
the component of $d^4\mathbf r/ds^4$ transverse to the first
three frame vectors has magnitude $K_2$, so that
$|\Delta_4(s)|=K_2^2$. Thus, for $D\geq4$,
\begin{equation}
K_2=\frac{\sqrt{|\Delta_4(\tau)|}}{\tilde{s}^{10}} .
\label{app:second-null-curvature}
\end{equation}
In these formulas the higher curvatures are taken to be non-negative.

The first null curvature $K_1=K$, which is the only curvature in
three dimensions, is signed in accordance with Eqs.~\eqref{ff}
and~\eqref{pa}:
$2K=(d^3\mathbf r/ds^3)^2$.
From Eq.~\eqref{app:null-pseudoarc} we find
\begin{equation}
\frac{d^3\mathbf r}{ds^3}
=\frac{\dddot{\mathbf r}}{\tilde{s}^{3}}
-\frac{3\dot{\tilde{s}}}{\tilde{s}^{4}}\ddot{\mathbf r}
+\left(\frac{3\dot{\tilde{s}}^{\,2}}{\tilde{s}^{5}}
-\frac{\ddot{\tilde{s}}}{\tilde{s}^{4}}\right)\dot{\mathbf r}.
\label{app:third-pseudoarc-derivative}
\end{equation}
Using $\dot{\mathbf r}^{\,2}=0$,
$\dot{\mathbf r}\ddot{\mathbf r}=0$,
$\dot{\mathbf r}\dddot{\mathbf r}=\tilde{s}^4$,
and
$\ddot{\mathbf r}\dddot{\mathbf r}
=-2\tilde{s}^3\dot{\tilde{s}}$,
we obtain
\begin{equation}
 \displaystyle
K=\frac{\dddot{\mathbf r}^{\,2}}{2\tilde{s}^{6}}
+\frac{9\dot{\tilde{s}}^{\,2}}{2\tilde{s}^{4}}
-\frac{\ddot{\tilde{s}}}{\tilde{s}^{3}} .
\label{app:signed-torsion}
\end{equation}
For $\tau=s$, one has $\tilde{s}=1$, so this expression reduces
to $K=\frac12(d^3\mathbf r/ds^3)^2$.


\section{The components of the shift vector}\label{a-proof}
 {In this appendix we derive the expression} \eqref{a-vec} for the shift vector $\mathbf a$, and the identity $\mathbf p\,\mathbf a=0$ which reduces the exact term in \eqref{spin-primitive} to $\dd(\fs\,\Gamma)$. We write
\[
\mathbf a=\frac{\W}{m^2}\,\hat{\mathbf e},\qquad
\hat{\mathbf e}:=\mathbf e_1-\frac{\pi}{q}\,\mathbf e_+ .
\]

Using the parametrization of Section~\ref{sec:frame}, we have $\mathbf e_1=\mathbf u+\ell\,\mathbf e_+$,
$\mathbf e_+=\frac{e^\sigma}{\sqrt2}(1,\cos\varphi,\sin\varphi)$,
$q=\mathbf p\mathbf e_+=\frac{e^\sigma}{\sqrt2}C$ and $\pi=C'+\ell\,q$ (in Case~1 with $\ell=P_\sigma/c_1$,
directly in Cases~2 and~3). Hence
\[
\mathbf e_1-\frac{\pi}{q}\,\mathbf e_+
=\mathbf  u+\ell\,\mathbf e_+-\frac{C'}{q}\,\mathbf e_+-\ell\,\mathbf e_+
=\mathbf u-\frac{C'}{q}\,\frac{e^\sigma}{\sqrt2}(1,\cos\varphi,\sin\varphi)
=\mathbf u-\frac{C'}{C}\,(1,\cos\varphi,\sin\varphi) .
\]

Next we show that $\mathbf a=\frac{\W}{m^2}\hat{\mathbf e}$ reproduces \eqref{a-def}, i.e.\ that
$a^\mu\,\partial p_\mu/\partial\beta=a_\beta$ and $a^\mu\,\partial p_\mu/\partial\theta=a_\theta$.
Here $\varphi$ is held fixed, so that only $p_\mu$ is differentiated, and $a^\mu$ is contravariant while
$p_\mu$ is covariant, so the contraction is a plain sum. With
$u^\mu=(0,-\sin\varphi,\cos\varphi)$ and
$C'=p_\mu u^\mu=-p_1\sin\varphi+p_2\cos\varphi=-m\sinh\beta\sin\delta$ we have $C'/C=-\sinh\beta\sin\delta/D$, and
\begin{align*}
\frac{\partial p_\mu}{\partial\beta}&=m(\sinh\beta,\ \cosh\beta\cos\theta,\ \cosh\beta\sin\theta),&
\frac{\partial p_\mu}{\partial\theta}&=m\sinh\beta(0,\ -\sin\theta,\ \cos\theta),\\
u^\mu\frac{\partial p_\mu}{\partial\beta}&=-m\cosh\beta\sin\delta,&
u^\mu\frac{\partial p_\mu}{\partial\theta}&=m\sinh\beta\cos\delta,\\
(1,\cos\varphi,\sin\varphi)^\mu\frac{\partial p_\mu}{\partial\beta}&=m(\sinh\beta+\cosh\beta\cos\delta),&
(1,\cos\varphi,\sin\varphi)^\mu\frac{\partial p_\mu}{\partial\theta}&=m\sinh\beta\sin\delta .
\end{align*}
Therefore
\begin{align*}
\hat e^\mu\frac{\partial p_\mu}{\partial\beta}
&=-m\cosh\beta\sin\delta+\frac{m\sinh\beta\sin\delta}{D}(\sinh\beta+\cosh\beta\cos\delta)\\
&=\frac{m\sin\delta}{D}\big[-\cosh\beta\,D+\sinh^2\beta+\sinh\beta\cosh\beta\cos\delta\big]
=-\frac{m\sin\delta}{D},
\end{align*}
\begin{align*}
\hat e^\mu\frac{\partial p_\mu}{\partial\theta}
&=m\sinh\beta\cos\delta+\frac{m\sinh^2\beta\sin^2\delta}{D}
=\frac{m\sinh\beta}{D}\big[\cosh\beta\cos\delta+\sinh\beta\big].
\end{align*}
Multiplying by $\W/m^2=\fs/m$ gives
$a_\beta=-\fs\sin\delta/D=-\tP\sin\delta$, and
$a_\theta=\fs\sinh\beta(\sinh\beta+\cosh\beta\cos\delta)/D=\fs(\cosh\beta\,D-1)/D=\fs\big(\cosh\beta-\tfrac1D\big)$,
where we used $\cosh^2\beta-\sinh^2\beta=1$. This is \eqref{a-def}.

Finally, since $p_\mu u^\mu=C'$ and $p_\mu(1,\cos\varphi,\sin\varphi)^\mu=C$,
\[
p_\mu\hat e^\mu=C'-\frac{C'}{C}\,C=0,
\]
so $\mathbf p\, \mathbf  a=0$ and the exact term $\dd\big(\fs\,\Gamma-\mathbf  p\, \mathbf a\big)$ in \eqref{spin-primitive}
reduces to $\dd(\fs\,\Gamma)$.


\end{document}